\documentclass[aip,jcp,preprint,amsmath,amssymb,nofootinbib]{revtex4-2}
\usepackage[T1]{fontenc}
\usepackage{lmodern,graphicx,microtype,booktabs}
\usepackage[hidelinks]{hyperref}
\newenvironment{proof}{\par\noindent\textit{Proof.}\enspace}{\hfill$\square$\par}
\newtheorem{lem}{Lemma}
\newtheorem{mainthm}{Theorem}
\newtheorem{prop}{Proposition}

\newcommand{\head}[1]{\par\smallskip\noindent\textit{#1}\enspace}
\newcommand{\sub}[1]{\subsection{#1}}
\newcommand{\lev}{\mathsf E}
\newcommand{\err}{\mathfrak b}

\newcommand{\C}{\mathbb C}
\newcommand{\HF}{\mathrm{HF}}
\newcommand{\ex}{\mathrm{ex}}
\newcommand{\ip}[2]{\langle #1,#2\rangle}

\newcommand{\tr}{\operatorname{Tr}}
\newcommand{\Id}{\mathbf 1}
\newcommand{\D}{\mathcal D}
\newcommand{\B}{\mathcal B}
\newcommand{\K}{H_{\rm site}}
\newcommand{\T}{\mathcal T}
\newcommand{\op}{\mathrm{op}}
\newcommand{\ph}{\phi}
\newcommand{\vphi}{V_\ph}
\newcommand{\popc}{\mathrm{pop}}
\newcommand{\excess}{\Delta T_{\HF}}
\newcommand{\refdoi}[2]{\href{https://doi.org/#1}{#2}}
\begin{document}
\title{Correlation energy lost by fixing the Hartree--Fock density in a resonant three-center ion}
\author{Myunglae Jo}
\thanks{ORCID: \href{https://orcid.org/0000-0003-1480-1717}{0000-0003-1480-1717}}
\email{myunglae.jo@knu.ac.kr}
\affiliation{Department of Physics, Kyungpook National University, Daegu 41566, Republic of Korea}
\begin{abstract}
Density functional calculations can be improved by evaluating the functional on the Hartree--Fock (HF) density. At that density, however, even the exact functional misses part of the correlation energy. We determine this loss for two electrons bound to a nucleus of charge $3K$ (the atom) and two nuclei of charge $2K$ (the pair), placed so that the orbitals of the atom and the pair stay in resonance as $K\to\infty$. On one such sequence the loss tends to $30.55\%$ of the correlation energy. Nearly all of it comes from the wrong mean electron population of the atom. Fixing that population alone costs $30.36\%$, because double occupation of the atom can then fall only by as much as double occupation of the pair, which has a probability of just $2\%$ in the HF state. The remaining $0.19$ percentage points arise in the bond, where the density also fixes the norm of one electron's state for each position of the other. We derive both limits from the Coulomb Hamiltonian, with errors $O((\log K)^{-2})$. A finite-basis calculation at $K=128$ gives $29.95\%$ at fixed mean population. In the limit of this sequence the missing charge transfer also places the exact kinetic energy $3.105\%$ below the HF value. In $\mathrm{H}_2$, where symmetry fixes the mean populations, the restricted HF density costs an estimated $0.56\%$ at $1.40$ bohr and $3.85$--$3.89\%$ in two bases at $2.25$ bohr, about four to five times what our limiting formula for two isolated levels gives.
\end{abstract}
\maketitle

\section{Introduction}\label{intro}

When a density functional gives a poor self-consistent density, evaluating the same functional on the Hartree--Fock (HF) density often improves the energy.\cite{Kim,Nam,Song} The HF density has an error of its own, however. Evaluated on any approximate density, the exact functional returns the lowest energy that the electrons can reach at that density, and this energy lies above the true ground-state energy. The difference has been introduced as a measure of density errors,\cite{Sim,DD} and Kim \textit{et al.}\ call it the ideal density-driven error.\cite{Kim26} They note that it is very difficult to calculate for most electronic systems, and they evaluate it for approximate densities of one-electron systems and of the two-site Hubbard dimer. Here we calculate it, in the limit of large nuclear charge, for the HF density of a family of two-electron ions with Coulomb interactions in three dimensions, and we ask what in the density causes it.

The density can be wrong in two ways. Near a charge-transfer resonance HF can put the wrong mean number of electrons on each fragment. In a two-site model these mean populations are the whole density. In a molecule the density also varies within the fragments and through the bond, even when the fragment orbitals barely overlap. We therefore ask two questions in turn. How much of the correlation energy is lost if only the mean population of a fragment is held at its HF value? How much more is lost if the whole HF density is held?

Our ions have nuclei of charges $3K$, $2K$, and $2K$. The first nucleus is an atomic fragment, and the other two form a pair. We choose the distances so that the two lowest Hartree orbitals, one mainly on the atom and one mainly on the pair, stay split by an energy comparable to their residual repulsion as $K$ grows. This keeps a finite amount of charge transfer in the exact state. For the two sequences of geometries that we study, fixing the mean population costs about $30\%$ of the correlation energy in the limit $K\to\infty$. Fixing the whole density adds only $0.19$ or $0.30$ percentage points (Table~\ref{tab:results}). These values belong to ions tuned to resonance at large nuclear charge and should not be read as typical of molecules. In $\mathrm H_2$, by contrast, symmetry removes the population cost, and we estimate a density loss of $0.56\%$ at $1.40$ bohr and of $3.85$--$3.89\%$ at $2.25$ bohr (Sec.~\ref{hydrogen}).

The large cost of the population has a simple origin. In the HF state of the first sequence each electron is on the atom with probability $0.85$, independently of the other. Both electrons are therefore on the atom with probability $0.72$ and on the pair with probability $0.02$. Correlation lowers the repulsion by moving weight from these two configurations to those with one electron on each fragment. Nearly all of this weight is on the atom, so the exact ground state takes most of it from there and transfers $0.13$ electrons to the pair. A fixed mean population forbids any net transfer. The mean number of electrons on the atom is one plus the difference between the two probabilities of double occupation [Eq.~\eqref{balance}]. Both must then fall by the same amount, and the pair has only $0.02$ to give. The repulsion that HF leaves out is about thirty times larger when both electrons are on the pair than when both are on the atom, because the HF mean field already accounts for most of the repulsion between two electrons on the atom. Removing most of the double occupation of the pair still recovers about $70\%$ of the correlation energy (Sec.~\ref{origin}). The rest requires a net transfer. In the limit a two-site model contains this cost in full.

The whole density imposes a condition that the two-site model lacks, because that model has no positions between the fragments. Fix the position of one electron. The two-electron amplitude, divided by the HF orbital at that position, is then a state of the other electron, which we call the conditional state. At fixed density the conditional state has unit norm at almost every position, because the density prescribes the probability of finding the first electron there. Because the electrons are correlated, the state of the second depends on which fragment holds the first. As the first electron crosses from the atom to the pair, the state of the second therefore has to turn from one unit vector into another through unit vectors. If only the mean population is fixed, the norm may drop inside the bond, and the state can take the straight path between the same two vectors. The kinetic energy is quadratic in the gradient of this state, so the one-body cost grows as the square of the length of the path. The path is the arc at fixed density and the chord at fixed mean population. In the first sequence the two vectors are only about $15^\circ$ apart, so the arc is barely longer than the chord and the additional cost is small. It does not vanish as the fragments separate. By the variational principle for the second level, a function that changes from one fragment to the other has a gradient energy of at least its variance times the splitting of the two lowest Hartree orbitals [Eq.~\eqref{transform}]. In the limit there are states with the HF density that reach this least value (Appendix~\ref{app:cost}). The cost of the turn is therefore proportional to the splitting, and the tuning keeps the correlation energy proportional to it as well.

The missing charge transfer also affects the kinetic energy. At resonance the two fragments bind an electron equally strongly, but its kinetic energy is lower on the pair (Sec.~\ref{geometry}). The transfer therefore lowers the exact kinetic energy, and HF overestimates it. Crisostomo, Levy, and Burke conjectured the opposite ordering for real-space Coulomb systems without symmetry breaking.\cite{CLB,LMP} Giarrusso and Pribram-Jones found the reversal in the asymmetric Hubbard dimer.\cite{GP} For Coulomb systems, recent unrefereed reports describe it with four centers (Fei, Theorem~2.1)\cite{Fei} and with three nuclei in the charge ratio $3{:}2{:}2$ used here (Yang, Theorem~1.1).\cite{Yang} Both proofs fix the separation of the fragments first and then weaken the repulsion, whereas our separation, in units of the orbital size, grows with $K$ so that the charge transfer stays finite. A public repository reports a construction in which, as in ours, the orbital splitting and the repulsion vanish together, with three-center examples at large nuclear charge whose exact kinetic energy lies more than $3\%$ below the HF value (RELATIVE, Theorem~C).\cite{CXY} All three report that the global HF minimum of their systems is a unique closed shell. Fei separates the kinetic change at fixed density from the change in the von Weizs\"acker energy. We compute the limiting excess for our two sequences, $3.105\%$ and $4.113\%$, and prove for them as well that, once $K$ is large enough, the closed shell is the global HF minimum over all determinants of complex spinors. Our main question concerns the total energy, namely how much of the correlation energy remains within reach at the HF population and at the HF density.

Section~\ref{searches} defines the two searches and relates them to the density functional correlation energy. Sections~\ref{family}--\ref{why} introduce the ions, give the limiting losses, and explain why the density costs more than the population. Section~\ref{limitmain} treats the kinetic energy. Section~\ref{finite} tests the population loss and the kinetic excess of the ion at finite charge, estimates the density loss of $\mathrm H_2$, and solves both constrained problems on one grid for a double well.

\section{Two constrained searches}\label{searches}

Consider two electrons in the field of fixed nuclei that form two fragments, $A$ and $B$. We use atomic units and omit the nuclear repulsion, which is common to all states compared at a given geometry. Let $H_{\rm phys}$ be the nonrelativistic electronic Hamiltonian, $E$ its ground-state energy, and $F$ the global HF minimum. We call $F-E$ the correlation energy. In the cases below the reference state doubly occupies one real orbital. For the ions we prove that it is the global HF minimum once $K$ is large enough (Appendix~\ref{gram}). In the orbital-basis calculations we test this numerically, and for the double well we do not address it (Sec.~\ref{finite}). Let $m$ denote the density of the reference state and $n$ the exact density. Both integrate to two.

To count the electrons on $A$, choose a weight $\eta$ that equals one near $A$ and zero near $B$, and set $\widehat N_A=\eta(1)+\eta(2)$. We write $2p$ for the HF mean of $\widehat N_A$ and $q=1-p$. Let $\Gamma$ range over positive trace-one operators on the antisymmetric two-electron space with finite kinetic energy. Write $E[\Gamma]=\operatorname{Tr}(H_{\rm phys}\Gamma)$, with expectations in the form sense, and let $\rho_\Gamma$ denote the spin-summed density. We use the constrained-search formulation of the interacting energy\cite{Levy,LiebDFT} and define
\begin{align}
 E_{\popc}&=\inf_{\operatorname{Tr}(\widehat N_A\Gamma)=2p} E[\Gamma],&
 E_m&=\inf_{\rho_\Gamma=m} E[\Gamma] .\label{search}
\end{align}
The first search holds only the mean population. The number of electrons on $A$ may still fluctuate, as in constrained density functional calculations.\cite{Ded,WV,Kaduk} The second holds the density at every point. The HF determinant is feasible in both searches, and every state of density $m$ has the specified mean. Hence
\begin{equation}
 E\le E_{\popc}\le E_m\le F .\label{ordercost}
\end{equation}
We call
\begin{equation}
 \frac{E_{\popc}-E}{F-E}\qquad\text{and}\qquad \frac{E_m-E}{F-E}\label{fractions}
\end{equation}
the \emph{population loss} and the \emph{density loss}. Each is the fraction of the correlation energy that the constraint puts out of reach. The density loss contains the population loss, and the difference is due to the shape of the density beyond its mean populations.

The energy $E_m$ is the value that the exact functional assigns to the HF density in the given external potential, so $E_m-E$ is the ideal density-driven error of that density. It also relates two correlation energies. The determinant of density $m$ minimizes the noninteracting kinetic energy at that density, because it doubly occupies one real orbital. Its Hartree and exchange energies coincide with the usual closed-shell Kohn--Sham values. Thus, in the continuum, the exact correlation functional evaluated at the HF density obeys\cite{GE,Gross}
\begin{equation}
 E_m-F=E_c[m],\qquad
 \frac{E_m-E}{F-E}=1-\frac{E_c[m]}{E-F}.\label{Ecm}
\end{equation}
Both $E_c[m]$ and $E-F$ are negative. The functional $E_c$ is commonly studied by turning on the electron repulsion at fixed density.\cite{CS,Teale,Teale2} Here the fixed density is that of HF, and $E_c[m]$ is the part of the correlation energy recoverable at that density. Levy considered instead the full correction to the HF energy as a functional of the HF density.\cite{LevyHF} An approximate functional evaluated on $m$ adds errors of its own, among them delocalization and static correlation errors.\cite{Cohen} Whether the HF density improves such a calculation depends on the sensitivity of the functional to density errors,\cite{Song} and Graf and Thom compared noninteracting kinetic energies to guide the choice between the self-consistent and the HF density.\cite{GT} We consider the exact functional only.

Familiar cases show one cost without the other. In a two-site model the populations determine the density, so the two searches coincide and the density has no further cost. In a homonuclear molecule with an inversion-symmetric closed shell, HF and the exact state both have one electron on each side on average. The population then costs nothing, and the entire loss comes from the shape of the density. The resonant ion has both costs, and both can be computed in a limit.

\section{A resonant three-center ion}\label{family}

\subsection{Geometry and energy scales}\label{geometry}
Place a nucleus of charge $3K$ at the origin and two nuclei of charge $2K$ at $(D e_1\pm4 e_2)/(aK)$, where $e_1,e_2$ are orthogonal unit vectors. The first nucleus is fragment $A$, the atom, and the other two are fragment $B$, the pair. Let $K$ tend to infinity through positive integers. We regard the nonrelativistic Hamiltonian at large nuclear charge as a model. In scaled coordinates $x=aK r_{\rm phys}$ the electronic Hamiltonian is
\begin{align}
 H_{\rm phys}/(aK^2)&=H=h(1)+h(2)+\lambda W,\qquad \lambda=1/K,\label{scale}\\
 h&=-a\nabla^2/2-V_A-V_B(\cdot-De_1),\qquad W=|x_1-x_2|^{-1}.\nonumber
\end{align}
Here $V_A(x)=3/|x|$ and $V_B(x)=2/|x-4e_2|+2/|x+4e_2|$. We write $E',F'$ for the energies $E,F$ divided by $aK^2$. Kinetic energies acquire the different factor $(aK)^2$ upon returning to physical coordinates.

\begin{figure}[tb]
\centering
\includegraphics[width=.94\linewidth]{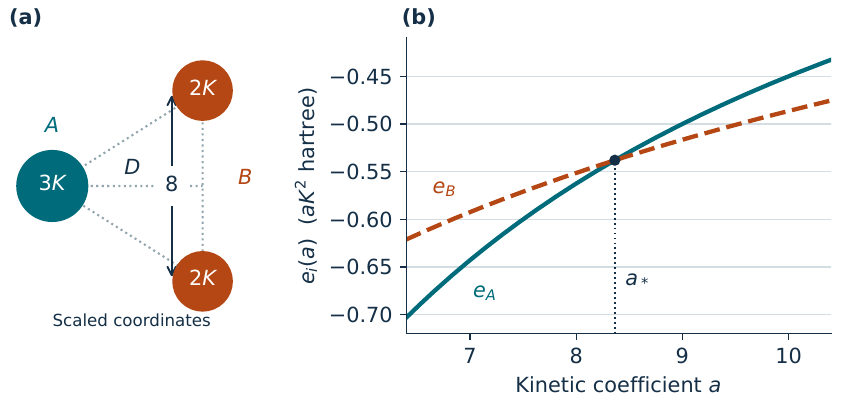}
\caption{(a) The three nuclei in scaled coordinates. (b) The isolated electronic energies, with the repulsion of the nuclei omitted. Varying the kinetic coefficient $a$ changes the physical separation $8/(aK)$ within the pair. The two curves cross with different slopes, so equal binding energies correspond to unequal kinetic energies.}\label{fig:cross}
\end{figure}

The geometry has two parameters. The scaled atom--pair distance $D$ corresponds to a physical distance $D/(aK)$, and $a$ fixes the physical separation $8/(aK)$ of the two nuclei of the pair. Changing $a$ thus changes the size of the pair in units of the orbital radius. Let $e_i(a)$ be the ground energy of the isolated operator $-a\nabla^2/2-V_i$ and $u_i(a)$ its normalized positive orbital. The atomic curve is $e_A(a)=-9/(2a)$. The two curves cross once, at $a_*\simeq8.36413$ (Fig.~\ref{fig:cross}). Their slopes are the isolated kinetic energies in the scaled coordinates,
\begin{equation}
 t_i=e_i'(a_*)=\tfrac12\|\nabla u_i(a_*)\|_2^2,\qquad
 a_*^2t_A=4.5,\quad a_*^2t_B\simeq2.48297 .\label{slopes}
\end{equation}
We call the crossing the resonance of the isolated fragments. There an electron is bound equally strongly by the two isolated fragments but has the smaller kinetic energy on the pair. A change in population therefore changes the kinetic energy even at resonance. Appendix~\ref{appA} proves the sign of $t_A-t_B$, and Sec.~S6 of the supplementary material encloses the numerical values.

\subsection{Fixing the population and the splitting}

The HF orbital sets the reference population. Let $\phi$ be the positive normalized spatial orbital that minimizes the closed-shell energy. It obeys
\begin{equation}
 k\phi=\mu\phi,\qquad k=h+\lambda V_\phi,\qquad
 V_\phi(x)=\int\frac{\phi(y)^2}{|x-y|}\,dy ,\label{hart}
\end{equation}
and the HF density is $m(r_{\rm phys})=2(aK)^3\phi(aKr_{\rm phys})^2$. In the scaled coordinates we take the weight $\eta(x)$ equal to one for $x\cdot e_1\le D/3$, zero for $x\cdot e_1\ge 2D/3$, and linear between these planes.

Let $\kappa$ be the gap between the two lowest spatial levels of the local Hartree operator $k$. Correlation transfers charge at the cost of this gap. If the gap is much larger than the residual repulsion, the transfer disappears in the limit. If it is much smaller, the closed shell is unstable. We therefore tune the gap to the scale of the repulsion. Use $J_v=\int |v|^2V_v$ with $V_v$ defined as in Eq.~\eqref{hart}, and $J_*=J_{u_A(a_*)}+J_{u_B(a_*)}$. At finite separation the electrons repel each other even on different fragments, so we measure the residual repulsion by
\[
 \widehat J(a,D)=\frac{15}{8a}+J_{u_B(a)}-\frac{2}{D}.
\]
The first two terms are the self integrals of the isolated orbitals at the actual $a$, which accounts for the change of the orbitals as the pair separation varies. The last term subtracts twice the leading interfragment integral, $1/D$.

Choose a population fraction $p$ and an interaction parameter $c$ from Table~\ref{tab:results}. With $q=1-p$ and $R=pq$, solve for $a,D$ at each $K$ by imposing
\begin{equation}
 \int\eta\phi^2=p,\qquad
 \kappa\operatorname{Var}_{\phi^2}(\eta)=\lambda \widehat JR/c .\label{tuning}
\end{equation}
We take the variance with respect to $\phi^2 dx$. The first condition sets the HF mean population of the atom to $2p$. The second sets the ratio of the gap to the repulsion, since the variance tends to $R$ as the fragments separate. We use the product of the gap and the variance because it is $O(D^{-2})$ uniformly even away from resonance. This bound controls the large-$D$ edge of the domain in which we solve for both parameters.

Let $I=[a_-,a_+]$ be the fixed interval about $a_*$ and $D_0$ the lower cutoff on the scaled separation chosen in Appendix~\ref{appA}. For all sufficiently large $K$ a root exists in $I\times[D_0,\infty)$. Along any sequence of roots in that strip, $a\to a_*$ and $\lambda J_*/\kappa\to c$. The third level stays a positive distance above the ground level. We call the sequences obtained from the two rows of Table~\ref{tab:results} the \emph{tuned sequences}. To close the first gap at the prescribed rate requires $D\sim (a_*/3)\log K$ (Appendix~\ref{rate}). The fragments therefore separate slowly on the orbital scale while their physical separation shrinks. The prefactor of the exponentially small splitting still matters at accessible charges. At $K=32$ the leading logarithm gives $9.66$, compared with $D\simeq29$ in the numerical solution of Sec.~\ref{ratemain} (Table~S7). Ying \textit{et al.}\ considered a related scaling limit of electrons and ions, in which a one-band description becomes exact across different correlation regimes.\cite{Ying}

\subsection{Stability of the closed shell}\label{stability}

Both constrained searches depend on which determinant minimizes the HF energy. For a positive ion a minimizer exists,\cite{HF,Lions} and unrestricted HF theory excludes partially filled levels.\cite{Bach} Neither fact determines which orbitals are occupied. The closing gap of the Hartree operator also prevents a direct application of uniqueness results for high-charge closed-shell atoms.\cite{GH}

Let $\chi$ be the real orbital of the second level, at $\mu+\kappa$. Mixing $\chi$ with opposite signs into the two spin orbitals gives a triplet instability when $\kappa-2\lambda J<0$, where $J$ is the exchange integral between $\phi$ and $\chi$. The zero of this curvature is the Coulson--Fischer point for this rotation.\cite{CF,CP,SP} With the exchange-to-gap ratio $d=\lambda J/\kappa$, we call the limiting curvature factor the \emph{stability margin},
\begin{equation}
 \lim_{K\to\infty}(1-2d)=1-2cR .
\end{equation}
Positive curvature along one rotation alone cannot exclude a lower minimum elsewhere. Appendix~\ref{gram} bounds the energy difference for every determinant of two complex spinors, including determinants orthogonal to the reference. Both positive margins in Table~\ref{tab:results} suffice for the closed shell to be the unique minimizing occupied subspace for all sufficiently large $K$. It preserves the spatial symmetries of the field, as does the exact singlet.

\section{Limiting losses}\label{costmain}
\subsection{The effective two-site Hamiltonian}\label{effective}

In the limit the two electrons occupy two orbitals, one on each fragment. Choose the sign of $\chi$ so that its overlap with the translated pair orbital is positive. The orthonormal combinations
\begin{equation}
 \ell_A=\sqrt p\,\phi-\sqrt q\,\chi,\qquad
 \ell_B=\sqrt q\,\phi+\sqrt p\,\chi
\end{equation}
approach the two isolated ground orbitals in $H^1$ in their respective moving frames. In this basis put
\begin{equation}
 N=\begin{pmatrix}q&-\sqrt R\\-\sqrt R&p\end{pmatrix},\qquad
 L=\begin{pmatrix}q&0\\0&-p\end{pmatrix},\qquad
 \K=N_1+N_2+cL_1L_2 .\label{sites}
\end{equation}
The matrix $N$ is the one-electron energy above $\mu$ in units of $\kappa$, and $L$ is the deviation of the population of the atom from its HF mean $p$. The HF product state has energy zero. The correlation energy is of order $b_K=aK^2\kappa$.

To avoid dividing an orbital approximation error by the closing gap, we first subtract the closed-shell energy exactly [Eq.~\eqref{centered}]. This leaves $k-\mu$ for each electron and a centered interaction. On the two lowest orbitals, $(k-\mu)/\kappa$ has matrix $N$ exactly in the localized basis. The compressed interaction before multiplication by $\lambda/\kappa$ tends to $J_*L_1L_2$ as the localized self integrals approach their isolated values and the cross terms vanish. Since $\lambda/\kappa$ stays bounded, convergence of the orbital profiles suffices for this step. Appendix~\ref{exact} controls the contribution of higher orbitals.

Let $-s$ be the lowest eigenvalue of $\K$ with spin included. In the singlet basis of double occupation on $A$, one electron on each fragment, and double occupation on $B$, the matrix is
\begin{equation}
 \begin{pmatrix}
 2q+cq^2&-\sqrt{2R}&0\\
 -\sqrt{2R}&1-cR&-\sqrt{2R}\\
 0&-\sqrt{2R}&2p+cp^2
 \end{pmatrix}.\label{three}
\end{equation}
Each triplet has energy $1-cR$. Appendix~\ref{exact} shows that the ground state is a nondegenerate singlet with $s>0$ and that $(F-E)/b_K\to s$. The ground eigenvector also determines the limiting decrease $\Delta$ in $\langle\widehat N_A\rangle$ from $2p$.

Up to a constant, Eq.~\eqref{sites} is an asymmetric two-site Hubbard Hamiltonian. In units of the Hartree splitting the hopping is $\tau=\sqrt R$, the on-site repulsion is $U=c/2$ (so $U/(4\tau)=c/(8\sqrt R)$), and the bias multiplying $-(\widehat n_A-1)$ is $(p-q)(1+c/2)$. Indeed, on the two-electron space,
\begin{equation}
 L_1L_2=(\widehat d_A+\widehat d_B)/2
 -(p-q)(\widehat n_A-1)/2-R ,\label{dimer}
\end{equation}
where $\widehat n_A$ counts electrons on site $A$ and $\widehat d_i$ projects onto double occupation of site $i$. Fixing the site occupation gives the usual dimer constrained search.\cite{Car,CarErr} We refer to Eq.~\eqref{sites} as the two-site model.

\subsection{The two limits}\label{limits}

\begin{table}[tb]
\caption{Limiting fractions of the correlation energy lost. The denominator for each loss is $F-E$. The additional cost is expressed in percentage points (pp). The transfer $\Delta$ is the decrease in the mean number of electrons on the atom. Values are rounded after evaluating the two minima separately.}\label{tab:results}
\begin{ruledtabular}
\begin{tabular}{ccccccc}
$p$ & $c$ & $1-2cR$ & $\Delta$ & $100\Lambda_{\popc}$ & $100\Lambda_m$ & Extra (pp)\\
\hline
$17/20$ & $160/51$ & $1/5$ & 0.12924 & 30.35558 & 30.54775 & 0.19217\\
$4/5$ & $78/25$ & $1/625$ & 0.16706 & 29.80133 & 30.10405 & 0.30273\\
\end{tabular}
\end{ruledtabular}
\end{table}

\begin{mainthm}\label{mainthm}
Choose either pair $(p,c)$ in Table~\ref{tab:results}. For every sufficiently large integer $K$, Eq.~\eqref{tuning} has a solution in $I\times[D_0,\infty)$. Along any sequence of such solutions as $K\to\infty$, the closed shell is the unique HF minimizer up to rotations of the occupied spinors for all sufficiently large $K$. The two losses satisfy
\begin{equation}
 \Lambda_j=\lim_{K\to\infty}\frac{E_j-E}{F-E}=1+\frac{e_j}{s},
 \qquad 0<\Lambda_{\popc}<\Lambda_m<1 .\label{losses}
\end{equation}
For $0\le u\le q$ let
\begin{equation}
 C(u)=\frac{\sqrt{u(p-u)}+\sqrt{u(q-u)}}{\sqrt R},\qquad
 \theta(u)=\arccos C(u).
\end{equation}
Then
\begin{align}
 e_{\popc}&=\min_{0\le u\le q}\{4R[1-C(u)]+c(R-u)\},\label{chord}\\
 e_m&=\min_{0\le u\le q}\{2R\theta(u)^2+c(R-u)\}.\label{arc}
\end{align}
Each minimum is attained at a unique point in $(R,q)$. For $j=\popc,m$ the error in replacing the finite fraction by $\Lambda_j$ is $O((\log K)^{-2})$. In particular, all inequalities in Eq.~\eqref{ordercost} are strict for sufficiently large $K$.
\end{mainthm}

Here $2u$ is the limiting probability of finding one electron on each fragment, and $R=pq$ is the value of $u$ in the HF state. The second term in each minimum is the interaction energy, which both searches lower by the same amount at a given $u$. The first term is the one-body cost of the rearrangement, and it alone distinguishes the two searches. Appendix~\ref{app:cost} proves the limiting formulas, Appendix~\ref{rate} establishes the rate, and Sec.~S6 of the supplementary material encloses the values in Table~\ref{tab:results}. The proofs use only $1/2<p<1$, $c>0$, and $cR<1/2$, and so apply to every fixed pair $(p,c)$ in this range. We state the theorem for the two rows of the table, whose values are enclosed.

The limiting population loss does not depend on the details of the weight $\eta$. On these same geometries one can replace $\eta$ by any weight in $[0,1]$ that equals one near the atom and zero near the pair, in disjoint balls of radii proportional to $D$. Using the HF mean of the new weight as the target leaves $\Lambda_{\popc}$ unchanged. Indeed its compression still tends to the projector on the atom, so the marginal adjustment in Appendix~\ref{app:cost} has the same limit.

\subsection{Origin of the population loss}\label{origin}

\begin{table}[tb]
\caption{Limiting states for $p=17/20$ and $c=160/51$. The probabilities $P_{AA}$, $P_{AB}$, and $P_{BB}$ refer to both electrons on the atom, one on each fragment, and both on the pair. The exact state is the ground state of the two-site model. Energies are relative to HF in units of $b_K$. The last column is the fraction of the correlation energy lost.}\label{tab:weights}
\begin{ruledtabular}
\begin{tabular}{lcccccc}
State & $P_{AA}$ & $P_{AB}$ & $P_{BB}$ & $\langle\widehat N_A\rangle$ & Energy & Lost (\%)\\
\hline
HF & 0.7225 & 0.2550 & 0.0225 & 1.7000 & \phantom{$-$}0 & 100\\
Mean population fixed & 0.7037 & 0.2926 & 0.0037 & 1.7000 & $-0.04049$ & 30.36\\
Density fixed & 0.7038 & 0.2925 & 0.0038 & 1.7000 & $-0.04038$ & 30.55\\
Exact & 0.5773 & 0.4161 & 0.0066 & 1.5708 & $-0.05814$ & 0\\
\end{tabular}
\end{ruledtabular}
\end{table}

\begin{figure}[tb]
\centering
\includegraphics[width=.88\linewidth]{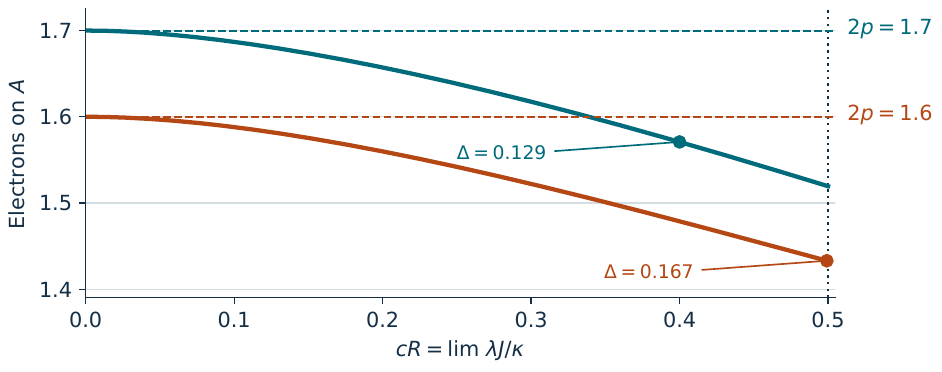}
\caption{Mean electron number on the atom in the limiting Hamiltonian. The HF value (dashed) stays at $2p$ along each tuning curve. Correlation shifts charge to the pair (solid). Points indicate the two choices of $cR$ in Table~\ref{tab:results}. The second, $cR=0.4992$, lies just inside the stable range. The horizontal axis gives the interaction strength in the limiting model, and the closed shell becomes unstable at $cR=1/2$ (dotted).}\label{fig:transfer}
\end{figure}

Table~\ref{tab:weights} shows how the constraint acts. Let $P_{AA}$, $P_{AB}$, and $P_{BB}$ be the probabilities of finding both electrons on the atom, one on each fragment, and both on the pair. The interaction $cL_1L_2$ is positive for double occupation of either fragment and negative for opposite occupation, so correlation raises $P_{AB}$ at the expense of $P_{AA}$ and $P_{BB}$. The mean population of the atom is
\begin{equation}
 \langle\widehat N_A\rangle=2P_{AA}+P_{AB}=1+P_{AA}-P_{BB}.\label{balance}
\end{equation}
In the exact limiting state $P_{AA}$ falls by $0.145$ and $P_{BB}$ by only $0.016$, because HF leaves only $q^2=0.0225$ in $P_{BB}$. The difference of the two decreases is the transfer $\Delta=0.129$ (Fig.~\ref{fig:transfer}).

At fixed mean population Eq.~\eqref{balance} makes the two decreases equal, and neither can exceed $q^2$. The probability $P_{AB}$ then rises only from $0.255$ to $0.293$, compared with $0.416$ in the exact state. The electrons can still remove most of $P_{BB}$. Relative to the HF mean field, double occupation of the pair is the most repulsive configuration, with the interaction $cp^2$ in Eq.~\eqref{three} compared with $cq^2$ on the atom. The ratio $(p/q)^2$ is $32$, since the HF mean field already accounts for most of the repulsion between two electrons on the atom. By removing most of $P_{BB}$ the electrons recover nearly $70\%$ of the correlation energy. The decrease of $P_{BB}$ by $0.019$ alone lowers the interaction by $cp^2\times0.019\simeq0.043$ in units of $b_K$, or $73\%$ of the correlation energy $s=0.058$. The other changes nearly cancel, and the net gain is $0.040$ (Table~\ref{tab:weights}). The remaining $30\%$ requires electrons to leave the doubly occupied atom without a matching decrease on the pair. That is a net transfer of charge, which the constraint forbids. The same balance governs the second row of Table~\ref{tab:results}, where $q^2=0.04$ and the loss is $29.80\%$.

The two rows lose nearly the same fraction because the second has a smaller $p$ but a larger $cR$. In the limiting formula the population loss grows with both. At $cR=0.4$, for example, Eq.~\eqref{chord} gives a population loss of $3.2\%$ at $p=0.60$ and $46.7\%$ at $p=0.95$, whereas the additional cost from Eq.~\eqref{arc} falls from $0.92$ to $0.03$ percentage points. At $p=1/2$ the population loss vanishes by symmetry and only the additional cost remains. The pairs with $p=0.60$ and $0.95$ lie in the range covered by the proofs (Sec.~\ref{limits}), whereas $p=1/2$ does not.

\section{Why the full density costs more}\label{why}

The two constrained states in Table~\ref{tab:weights} have nearly the same probabilities. Their energies differ because the density also constrains how one electron responds while the other crosses the bond. Condition on the fragment occupied by the first electron. The probabilities that its partner occupies the atom or the pair are the squares of the components of $v_A$ when the first electron is on the atom and of $v_B$ when it is on the pair,
\begin{equation}
 v_A=\frac{(\sqrt{p-u},\sqrt u)}{\sqrt p},\qquad
 v_B=\frac{(\sqrt u,\sqrt{q-u})}{\sqrt q} .\label{rows}
\end{equation}
Their inner product is $C(u)$. The one-body cost in the two-site model is $2R\|v_A-v_B\|^2=4R[1-C(u)]$. Only the end states enter this squared chord length, because the two-site model has no positions between the fragments.

\begin{figure}[tb]
\centering
\includegraphics[width=.93\linewidth]{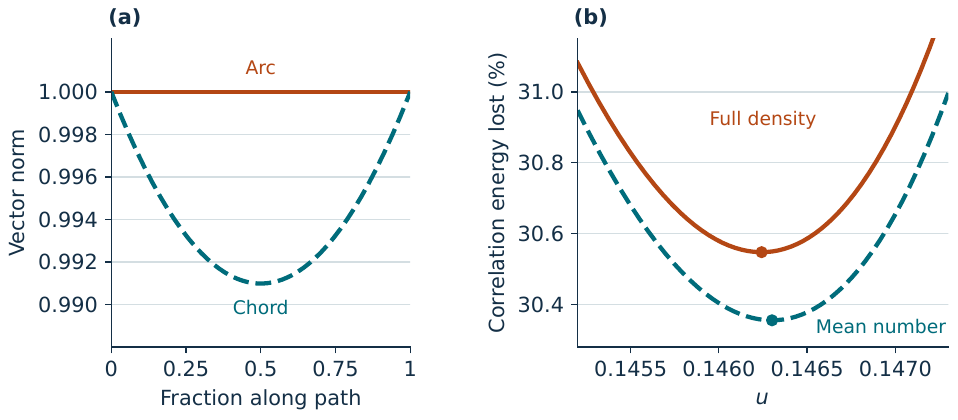}
\caption{Conditional states and the cost of constraining them. (a) Norm along each path from $v_A$ to $v_B$ for $p=17/20$ and $u=0.14624$. The chord leaves the unit circle, whereas the arc preserves the norm. The horizontal coordinate is the fraction of each path traversed. (b) The two objectives in Eqs.~\eqref{chord} and \eqref{arc} for $p=17/20$ and $c=160/51$, expressed as percentages of the correlation energy lost, near their minima. The dots are at separate minima.}\label{fig:arc}
\end{figure}

Fixing the density in the continuum constrains the state of the second electron at every intermediate position of the first. For a symmetric spatial amplitude $g(x,y)$ with the HF density, $\int |g(x,y)|^2dy=\phi(x)^2$. The conditional amplitude $g(x,\cdot)/\phi(x)$ therefore has unit norm for almost every $x$.\cite{Hunter,BBS,KKS} The norms of its two fragment projections specify a point on the unit circle. As $x$ moves from the atom to the pair, this point must travel along the circle from $v_A$ to $v_B$. By the variational principle for the Hartree gap, the gradient energy in units of $\kappa$ is at least twice the variance of the angle on this circle. In the limit the two fragments have weights $p,q$ and their angles differ by $\theta(u)$, so twice the variance tends to $2R\theta(u)^2$. The squared arc length in Eq.~\eqref{arc} thus replaces the squared chord length in Eq.~\eqref{chord} (Fig.~\ref{fig:arc}).

The extra cost is small because the angle is small. The two minima nearly coincide, so the difference between the two constrained energies in units of $b_K$ is close to the difference between the two one-body costs at the same $u$,
\begin{equation}
 2R\{\theta^2-2(1-\cos\theta)\}\simeq 2R\theta^2\,\frac{\theta^2}{12}.\label{estimate}
\end{equation}
For the first row of Table~\ref{tab:results} the minimum lies at $\theta=0.27$ rad, or $15.4^\circ$, and $\theta^2/12$ is about $0.006$. The one-body cost $2R\theta^2$ is $32\%$ of the correlation energy there, so Eq.~\eqref{estimate} gives $0.19$ percentage points, in agreement with the table. The second row has $\theta=18.6^\circ$, and the estimate is $0.30$ percentage points. The difference persists in the limit because it is a fraction of $b_K$, the scale of the correlation energy itself, however small the density in the bond becomes.

Exchange symmetry makes it harder to show that the lower bound is attained. Rotating a unit vector as a function of $x$ preserves its norm but need not give the same amplitude upon interchanging $x$ and $y$. In Appendix~\ref{app:cost} the ratio $\chi/\phi$ sets the angle of rotation. A two-dimensional matrix then normalizes the symmetric kernel in Eq.~\eqref{recover}. The resulting state has exactly the HF density at each sufficiently large finite $K$ and attains the angular cost in the limit.

The extra cost depends on how closely the density is fixed. If we let $\int|\rho_{\Gamma_K}-m|\,d^3r_{\rm phys}$ tend to zero at an unspecified rate, the least possible limiting loss is $\Lambda_{\popc}$,
\begin{equation}
 \inf_{\{\Gamma_K\}:\ \|\rho_{\Gamma_K}-m\|_1\to0}
 \liminf_{K\to\infty}\frac{E[\Gamma_K]-E}{F-E}=\Lambda_{\popc} .\label{relax}
\end{equation}
One can see the scale of the mismatch before making the small population adjustment of Appendix~\ref{app:cost}. In the fixed $(\ell_A,\ell_B)$ basis take a symmetric amplitude matrix with diagonal entries $\sqrt{p-u},\sqrt{q-u}$ and off-diagonal entries $\sqrt u$. Its square has diagonal $p,q$ and off-diagonal $\sqrt R\,C(u)$. Hence its density obeys
\[
 \|\rho_{\rm trial}-m\|_1=4\sqrt R\,[1-C(u)]\|\ell_A\ell_B\|_1 .
\]
The integral of $|\ell_A\ell_B|$ on the right tends to zero. At the population optimum this trial therefore gives the upper bound in Eq.~\eqref{relax}. The converse follows from the population lower bound in Appendix~\ref{app:cost}, since $0\le\eta\le1$ makes the error in mean population no larger than the integrated density error.

\section{Charge transfer and the kinetic energy}\label{limitmain}

The charge transfer whose absence from the HF state produces most of the loss also reverses the usual order of the exact and HF kinetic energies. For an atom the virial theorem relates each total energy to its kinetic energy, and the exact kinetic energy then exceeds the HF value by $F-E$. This argument assumes that both energies are stationary under dilation. At fixed molecular geometry electronic dilation also probes the nuclear forces,\cite{Slater,Lowdin} and the order can change.

The transfer $\Delta$ is positive on both tuned sequences. Since the pair has the smaller kinetic energy, the transfer lowers the kinetic energy relative to HF. We write $\excess=T_{\ex}-T_{\HF}$ and call $-\excess/T_{\HF}$ the HF kinetic excess. Appendix~\ref{exact} gives
\begin{equation}
 \lim_{K\to\infty}\frac{-\excess}{T_{\HF}}
  =\frac{(t_A-t_B)\Delta}{2(pt_A+qt_B)} .\label{inversion}
\end{equation}
The limiting HF excess is about $3.105\%$ of $T_{\HF}$ for the larger stability margin and $4.113\%$ close to the instability. A limit of the same form appears in the repository cited in Sec.~\ref{intro}, for other nuclear charges and another tuning [RELATIVE, Eq.~(R4)].\cite{CXY} The mechanism differs from the kinetic lowering by interference between atomic orbitals in Ruedenberg's analysis of the chemical bond.\cite{Rued} In Eq.~\eqref{inversion} the leading term comes from the change in occupation of orbitals with different \emph{internal} kinetic energies. It survives as the kinetic matrix element between the localized orbitals tends to zero. It therefore differs from the reversal in the Hubbard dimer,\cite{GP} which concerns the hopping energy. In our two-site model the hopping energy enters only on the smaller scale $b_K$.

Moving charge between the fragments changes their internal kinetic energy on the scale of $K^2$, while the total energy changes on the scale of $K$. Both electronic energies have leading term $-9K^2$, with corrections of relative order $1/D$ ($E\simeq-11.2K^2$ at $K=128$, Table~S8), and the relative error of HF in the total energy vanishes. The ratio $(F-E)/K$ tends to $a_*sJ_*/c$, about $0.060$ and $0.102$ hartree for the two rows of Table~\ref{tab:results}, respectively, using the uncontracted quadruple-zeta estimate $J_*\simeq0.3859$ (Table~S6). On the first sequence it is $0.051$ hartree at $K=128$ (Table~S8). Linear growth of the correlation energy also occurs in the four-electron atomic series.\cite{SH} Here the small orbital splitting is set by the geometry. Near equality of the fragment energies makes the redistribution inexpensive on the scale of the total energy.

The nuclear forces show why the virial argument does not apply. At each fixed geometry and charge $K$, multiply all nuclear positions by $\gamma$. For either electronic energy define the generalized force as minus its derivative at $\gamma=1$, when the derivative exists. Coordinate scaling gives $-\partial_\gamma E=E+T_{\ex}$ there and the corresponding HF identity. Thus
\begin{equation}
 {\cal F}_{\HF}-{\cal F}_{\ex}=F-E-\excess .\label{force}
\end{equation}
The common nuclear repulsion cancels. If both total energies were stationary under the same dilation, Eq.~\eqref{force} would give $\excess=F-E\ge0$, excluding this reversal. From Eqs.~\eqref{result} and \eqref{scaleF}, the ratio of this force difference to $F-E$ grows as $K\,a_*c(t_A-t_B)\Delta/(sJ_*)$.

The reversal must be distinguished from kinetic correlation at fixed density. For two electrons the minimum kinetic energy $T_s[\rho]$ at density $\rho$ is the von Weizs\"acker energy $\int|\nabla\sqrt{\rho}|^2/2$, attained by doubly occupying $\sqrt{\rho/2}$.\cite{HO} Our real closed shell therefore gives $T_{\HF}=T_s[m]$, and the separation made by Fei (Sec.~\ref{intro}) becomes
\begin{equation}
 \excess=\bigl(T_{\ex}-T_s[n]\bigr)+\bigl(T_s[n]-T_s[m]\bigr).\label{split}
\end{equation}
The first term is the kinetic correlation energy at the exact density and is nonnegative. A companion paper bounds it in terms of the Kohn--Sham gap at $n$ and fragment number fluctuations for two-electron singlets.\cite{companion} The reversal occurs when the decrease from $T_s[m]$ to $T_s[n]$ exceeds this kinetic cost. Neither term alone determines $E_m-E$, which also includes the interaction and external energies.

\section{Finite charges and molecules}\label{finite}
\subsection{The ion at finite charge}\label{ratemain}

Finite charge brings the fragments to a finite distance $D$, which grows only as $\log K$. Corrections of order $1/D$ to the residual repulsion come from the Coulomb interaction between the fragments and from the change in the isolated orbitals, and the tuning already includes them through $\widehat J$. Write $J_D$ for the Coulomb self integral of the signed density $\ell_A^2-\ell_B^2$. In units of the gap, the effective coupling is $c_D=\lambda J_D/\kappa$. Controlling the localized orbitals fixes the interaction matrix to order $D^{-2}$. The marginal estimates in Appendix~\ref{rate} allow the same accuracy in the two constrained energies in units of $b_K$. Together these estimates give
\begin{align}
 J_D&=J_{u_A(a)}+J_{u_B(a)}-2/D+O(D^{-2}),\\
 \frac{E_j-E}{F-E}&=1+\frac{e_j(c_D)}{s(c_D)}+O(D^{-2}).\label{finiteD}
\end{align}
Here $e_j(c_D)$ and $-s(c_D)$ use the prescribed $p$. Since $\operatorname{Var}_{\phi^2}\eta$ approaches $R$ exponentially in $D$, Eq.~\eqref{tuning} gives $c_D=c+O(D^{-2})$. The fractions therefore approach their limits with errors $O(D^{-2})$, or $O((\log K)^{-2})$ since $D\sim(a_*/3)\log K$ (Appendix~\ref{rate}). This accuracy requires the interfragment repulsion and the actual $a$ in $\widehat J$. With $J_*$ in place of $\widehat J$ the coupling would be off by a relative amount of order $1/D$.

We tested the population loss by full configuration interaction (FCI) on geometries that solve Eq.~\eqref{tuning} for $p=17/20$ and $c=160/51$. The orbital spaces T and Q consist of uncontracted He cc-pVTZ and cc-pVQZ primitives, with exponents multiplied by $(Z/2)^2$ on a nucleus of charge $Z$, and contain 51 and 99 spatial orbitals. To compute $E_{\popc}$ we added a multiple of $\widehat N_A-\langle\widehat N_A\rangle_{\rm RHF}$ to the Hamiltonian, where RHF denotes the restricted closed shell, and varied the multiplier until the ground state had the prescribed population. At that point the added term has zero expectation. The state attains the variational lower bound from the shifted Hamiltonian in the orbital basis.

\begin{table}[htbp]
\caption{Three-center calculations in the T basis at $p=17/20$ (PySCF grid level 2 for the population integrals). The transfer, relative kinetic change in percent, and population loss in percent refer to Eq.~\eqref{tuning}. The last column gives the population loss on a different geometry, obtained by imposing $d=0.4$ instead of the second condition. The models use $c_D$ at the same geometry as the FCI calculation. The kinetic columns give $100\excess/T_{\HF}$. The model values follow from Eq.~\eqref{inversion} at the tuned $a$, with the exact kinetic energy of the isolated atom and that of the isolated pair computed in T. Tables~S7--S9 of the supplementary material give further data.}\label{series}
\centering
\small\setlength{\tabcolsep}{4pt}
\begin{tabular}{rrrrrrrr}
\toprule
 & & & \multicolumn{2}{c}{Kinetic change (\%)} & \multicolumn{2}{c}{Loss (\%)} & Fixed $d$\\
\cmidrule(lr){4-5}\cmidrule(lr){6-7}
$K$ & $c_D$ & Transfer & FCI & Model & FCI & Model & Loss (\%)\\
\midrule
8 & 2.970 & 0.1151 & $-2.507$ & $-2.633$ & 25.22 & 28.66 & 27.08\\
16 & 3.042 & 0.1214 & $-2.597$ & $-2.633$ & 27.68 & 29.40 & 28.74\\
32 & 3.082 & 0.1248 & $-2.647$ & $-2.650$ & 28.96 & 29.80 & 29.56\\
64 & 3.104 & 0.1267 & $-2.680$ & $-2.675$ & 29.61 & 30.03 & 29.97\\
128 & 3.117 & 0.1277 & $-2.708$ & $-2.701$ & 29.95 & 30.15 & 30.16\\
\bottomrule
\end{tabular}
\end{table}

The population loss rises from $25.22\%$ at $K=8$ to $29.95\%$ at $K=128$ in T (Table~\ref{series}), toward the limit of $30.36\%$. In Q (grid level 3) it is $29.92\%$ at $K=128$. At $K=128$ the nuclear charges are $384$ and $256$. These calculations test the limit within the nonrelativistic model. Retuning the geometry to keep the exchange-to-gap ratio $d$ at its limiting value $cR=0.4$ instead gives the last column of the table, with a loss of $30.16\%$ at $K=128$.

\begin{figure}[htbp]
\centering
\includegraphics[width=.98\linewidth]{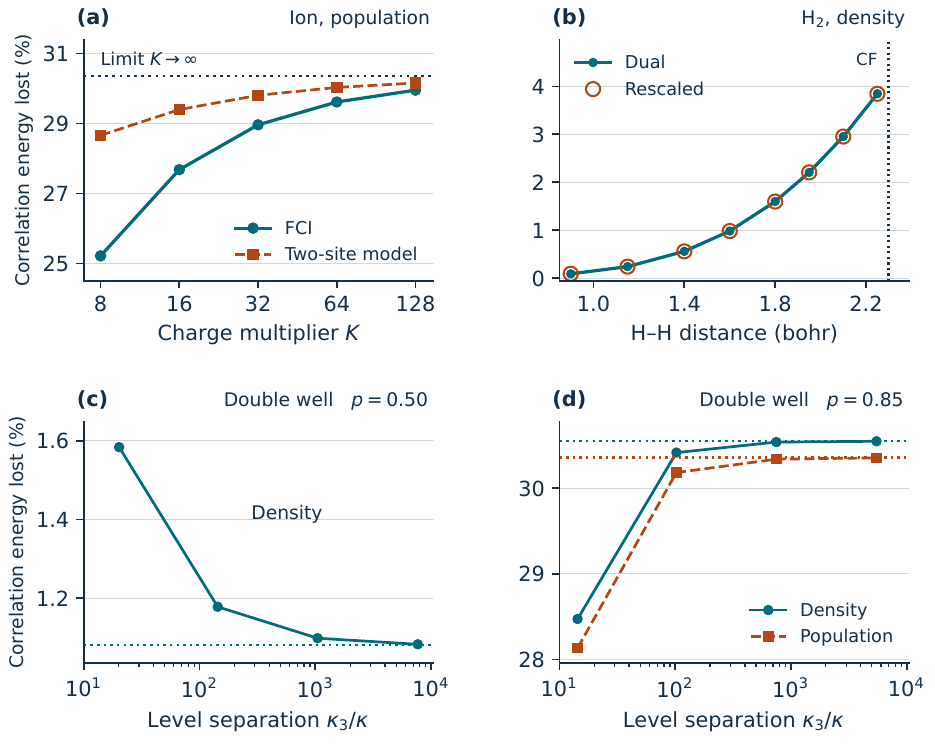}
\caption{Cost of fixing the mean population or the density. (a) Population loss of the three-center ion in the T basis on the geometries of Table~\ref{series}, with the two-site model at the coupling $c_D$ of each geometry (Table~S7). (b) Estimated density loss for the restricted HF density of $\mathrm{H}_2$ in aug-cc-pV5Z (Table~S1). Filled and open circles denote the dual and rescaled estimates. The vertical line marks the Coulson--Fischer point (CF) at $2.299$ bohr, where the lowest triplet curvature over all orbital rotations in this basis vanishes. The points shown lie before it and passed the numerical test for global minimality of the restricted closed shell in this basis (Secs.~S1.3 and S2). (c),(d) Double wells at $b=2.5,3.5,4.5,5.5$ from left to right, with mesh spacing $0.125$ (Table~S4). The population loss vanishes by symmetry in (b) and (c). Horizontal dotted lines give the corresponding limits of Theorem~\ref{mainthm} in (a) and of the limiting formulas in (c) and (d). The abscissas in (a), (c), and (d) are logarithmic.}\label{finitefig}
\end{figure}

The two-site model evaluated with $c_D$ at the same geometry overestimates the loss by $3.4$ percentage points at $K=8$ and by $0.2$ at $K=128$ [Fig.~\ref{finitefig}(a)]. Over this range the difference falls nearly as $1/K$ and has a simple form in the energies. In the T basis the calculated $F-E$ grows from $0.38$ hartree at $K=8$ to $6.50$ hartree at $K=128$, and at every $K$ it exceeds the two-site value $s(c_D)b_K$ by about $0.036$ hartree. The energy $E_{\popc}-E$ agrees with the two-site value within $0.003$ hartree. In the Q basis, at $K=32$ and $128$, the two differences are $0.035$ hartree and less than $0.004$ hartree (Sec.~S5). The calculations thus contain a correlation energy, independent of $K$, that the two-site model omits and the population constraint leaves within reach. A constant energy is expected from the higher orbitals. They lie above the two lowest by a gap of order one in scaled units, so their second-order contribution scales as $\lambda^2aK^2=a$, which stays bounded as $K$ grows.

The coupling $c_D$ is itself below $c$ at finite charge, through two effects of comparable size. From $K=8$ to $128$, the ratio $\operatorname{Var}_{\phi^2}(\eta)/R$ rises from $0.969$ to $0.997$, and $J_D/\widehat J$ from $0.977$ to $0.997$ (Table~S9). The variance correction is exponentially small in $D$, but $D$ grows only logarithmically in $K$. At the same five geometries, replacing the smooth population weight by a step at the midplane and resetting the target to its RHF mean changes the loss by less than $0.004$ percentage points.

Both projected matrices of Appendix~\ref{comp} were numerically positive for all tuned ions, in both orbital bases and for every grid tested (Sec.~S5). This supports global minimality of the closed shell within the orbital spaces. The sufficient continuum criterion of Appendix~\ref{gram} remains inconclusive at these charges.

At these charges the kinetic excess is, in relative terms, farther from its limit than the population loss. At $K=128$ it is $2.71\%$, compared with the limit $3.105\%$. The expansion in Appendix~\ref{rate} still allows a term proportional to $1/D$, of order $1/\log K$, because the tuning shifts $a$ from $a_*$ by order $1/D$ and changes the internal kinetic energies of the fragments. At $K=128$ the calculation gives $a=9.52$ and, in the T basis, $a^2t_B(a)=2.71$. The limiting values are $a_*=8.36$ and $a_*^2t_B=2.48$. Using the fragment energies at the computed geometry and the transfer at the coupling $c_D$ in Eq.~\eqref{inversion} gives an HF excess of $2.70\%$, close to the computed value. An excess also occurs without this tuning. With the isolated fragments in resonance and the atom--pair distance held at $2/K$ bohr, it is about $1\%$ at $K=4$ in both bases (Table~S5). At $K=1$ and $2$ the restricted closed shell is unstable at this geometry.

\subsection{Molecular hydrogen}\label{hydrogen}

To examine the density constraint in a molecule we turn to $\mathrm{H}_2$, where fixing the mean population of each half costs nothing (Sec.~\ref{searches}). The search over states of density $m$ then isolates the effect of the shape of the density.

We used a restricted HF (RHF) target density and a singlet FCI reference in aug-cc-pV5Z.\cite{Du,Ken,Woon} Maximizing the Lieb dual over a finite expansion of local potentials gives a lower bound on the constrained energy in the chosen orbital space in exact arithmetic.\cite{LiebDFT,WY,Teale} For a second estimate we rescaled the resulting amplitude by a product of one-electron factors that restores the RHF marginal on a grid, and kept the repulsion energy through first order in the deviation of these factors from one. The rescaled state can leave the orbital space, and the two estimates need not bracket the continuum energy.

At $1.40$ bohr both procedures give a loss of $0.56\%$ of the FCI correlation energy. By $2.25$ bohr the loss has risen to $3.85\%$ [Fig.~\ref{finitefig}(b)]. At each distance the estimates agree to within $0.001$ percentage points in aug-cc-pV5Z. The orbital basis matters more. In aug-cc-pVQZ the two estimates at $2.25$ bohr are $3.89\%$ and $3.88\%$ (Sec.~S1.4).

The limiting formula underestimates these values. At $p=1/2$, outside the range $1/2<p<1$ used in the proof of Theorem~\ref{mainthm}, eliminating $u$ in favor of the angle in Eq.~\eqref{arc} gives the two-level prediction
\[
 1+\frac{\theta^2/2-d\sin\theta}{\sqrt{1+d^2}-1},
 \qquad \theta=d\cos\theta,\quad 0\le\theta<\pi/2 .
\]
With the molecular values $d=0.114$ and $0.381$ at the two distances (Table~S1), this gives only $0.106\%$ and $0.999\%$, about a fifth and a quarter of the estimates. The formula assumes two isolated levels, but in $\mathrm H_2$ the energy difference $\kappa_3$ between the first and third Hartree levels is comparable to $\kappa$. Two equal charges $K$ at $d=0.4$, again with the restricted closed shell, show the trend with $\kappa_3/\kappa$. (At $K=1$ our test of its global minimality is inconclusive.) The ratio grows from $1.4$ at $K=1$ to $6.4$ at $K=8$. The estimated loss rises slightly at $K=2$ and then falls from about $4.2\%$ to $3.1\%$ (Fig.~S1), still well above the prediction of $1.0814\%$. At higher charges the estimates depend on the expansion of the potential (Sec.~S1.5 and Tables~S2 and S3), a sensitivity also found in finite-basis Kohn--Sham inversion.\cite{Shi,Gould}

\subsection{Both constraints in a double well}
A one-dimensional calculation can reach the two-level regime with both constraints imposed on the same grid. We prescribe the Hartree operator with wells $-\operatorname{sech}^2(x\pm b)$ and a step on the left to set $p$. For the interaction $(1+|x-y|^2)^{-1/2}$ we choose $\lambda$ so that $d=0.4$. The separation $2b$ then raises $\kappa_3/\kappa$ by orders of magnitude. At each mesh point the density fixes the squared norm of one row of the two-electron amplitude. The population fixes only a sum of these norms. We solve both constrained problems on the same grid, with mesh spacings $0.25$ and $0.125$ (Sec.~S3 and Table~S4). The reference energy $F$ is here that of the prescribed doubly occupied orbital. The global HF stability proof of Appendix~\ref{gram} concerns the three-center ion and does not cover the double well.

At $b=5.5$ and spacing $0.125$, the symmetric density loss is $1.0826\%$ and the population loss vanishes. For $p=0.85$ the losses are $30.5467\%$ and $30.3535\%$, respectively [Fig.~\ref{finitefig}(d)]. The spacing $0.25$ gives $30.5455\%$ and $30.3535\%$, so both meshes resolve the difference between the losses. In the symmetric well at $b=5.5$ the coarser mesh gives $1.0762\%$. The mesh shift of $0.0064$ percentage points exceeds the fine-grid discrepancy from $1.0814\%$.

\section{Conclusions}\label{discussion}

For two tuned sequences of three-center ions we have calculated what the exact functional loses when it is evaluated on the HF density. About $30\%$ of the correlation energy is out of reach in the limit of large charge for these two choices of $p$ and $c$, and nearly all of this loss is caused by the wrong mean population of the fragments. In the limit a two-site model captures this part. With the mean population fixed, double occupation can fall only by equal amounts on the two fragments, and one of them has almost none to give. The shape of the density in the bond adds $0.19$ or $0.30$ percentage points. This part is absent from the two-site model. The conditional state of one electron must turn at unit norm as the other electron crosses the bond, and the turn is only about $15^\circ$ or $19^\circ$. In a one-dimensional double well with the $p$ and the exchange-to-gap ratio of the first sequence, where we could impose both constraints numerically, the two losses at the largest separation also differ by $0.19$ percentage points.

In the limiting formulas a population loss of this size requires fragments with unequal populations and nearly degenerate orbitals, split by an energy comparable to the residual repulsion. The percentages depend on $p$ and $c$, belong to the two tuned sequences in a nonrelativistic model at large nuclear charge, and should not be read as typical values for molecules. For calculations that take their density from HF, they show that wrong fragment populations can carry nearly all of the ideal density-driven error of that density.

Molecular hydrogen shows the other extreme. Symmetry removes the population cost, and the estimated density loss grows from $0.56\%$ at $1.40$ bohr to $3.85$--$3.89\%$ at $2.25$ bohr in the two bases used. The limiting formula, which assumes two isolated levels, gives only about a fifth to a quarter of this loss.

In the ions the charge transfer missing from the HF state also reverses the order of the exact and HF kinetic energies. In the limit HF overestimates the kinetic energy by a finite fraction, although its relative error in the total energy vanishes. The reversal comes from the change in density between HF and the exact state. It is compatible with the nonnegative kinetic correlation energy at fixed density.

The two losses of the ion have been compared only in the limit. At finite nuclear charge we computed only the population loss. At $K=128$ it still lies about $0.2$ percentage points below the two-site value at the same coupling, as much as the two losses differ in the limit. Resolving that difference in the ion is an open numerical problem. The other open question concerns the limit. Allowing a density error that vanishes at an unspecified rate removes the extra cost [Eq.~\eqref{relax}]. We do not know whether an integrated error $o(\|\ell_A\ell_B\|_1)$, which vanishes faster than the integral of $|\ell_A\ell_B|$, forces the full cost of the arc.

\section*{Supplementary Material}
The supplementary material gives the orbital and grid calculations, stability tests, and numerical data for Fig.~\ref{finitefig} and Table~\ref{series}. It includes the constrained energies, tuning parameters, checks on basis and quadrature sensitivity, the calculations for equal nuclear charges, for the double wells, and for the three-center ion with distances proportional to $1/K$, and the rational enclosures of the limiting numbers.

\begin{acknowledgments}
M.J. acknowledges support from an Institute of Information \& Communications Technology Planning \& Evaluation (IITP) grant funded by the Korean government (IITP-2026-RS-2024-00437191), from National Research Foundation of Korea (NRF) grants funded by the Korean government (RS-2018-NR031074 and RS-2023-00256050), from the Ministry of Education (MOE) through the Glocal 30 program of Kyungpook National University, and from the MOE and Daegu Metropolitan City through the ANCHOR program of the Daegu ANCHOR Center (2026-ANCHOR-03-001).
\end{acknowledgments}
\section*{Author declarations}
\subsection*{Conflict of interest}
The author has no conflicts to disclose.

\subsection*{Author contributions}
\textbf{Myunglae Jo:} Conceptualization, Methodology, Formal analysis, Investigation, Software, Validation, Data curation, Visualization, Writing -- original draft, Writing -- review \& editing.
\section*{Data availability}
The article and its supplementary material contain the numerical tables. The programs, machine-readable results, and rational certificates are openly available in Zenodo\cite{Data} at \url{https://doi.org/10.5281/zenodo.25614187}.

\appendix
\section{Simultaneous tuning of the Hartree orbital and gap}\label{appA}
\begin{prop}For either pair $(p,c)$ of Table~\ref{tab:results} and all sufficiently large $K$, Eq.~\eqref{two} has a solution in the strip specified below. Every sequence of these solutions gives the two isolated profiles, the gap ratio in Eq.~\eqref{ratio}, and the interaction limit in Eq.~\eqref{lowmat}.\end{prop}
We give the continuum estimates because the accuracy needed below is set by the gap $\kappa$, which tends to zero. The construction uses the scaled operators of Sec.~\ref{family}. In these appendixes $r=\sqrt{R}$, $z=2p-1$, $T=-\nabla^2/2$ as a one-particle operator, and primes on electronic energies indicate division by $aK^2$.
\sub{The isolated crossing}\label{cross}
Write $e_i(a),u_i(a)$ for the scalar fragment ground energy and normalized positive orbital. We need a crossing $a_*$ where $e_A=e_B<0$ and
\begin{equation}\label{order}
 t_A>t_B,\qquad t_i=\ip{u_i(a_*)}{T u_i(a_*)}.
\end{equation}
For $A$, $e_A=-9/(2a)$. Scaling gives $a e_B(a)=b(4/a)$ where $b(s)$ is the lowest level of $T-2/|x-se_2|-2/|x+se_2|$. As $s\downarrow0$ this tends to $-8$ by form continuity (Sec.~\ref{analytic}). As $s\to\infty$ it tends to $-2$. For the lower bound localize to the two half-spaces with a sine--cosine transition on $-s/2\le x\cdot e_2\le s/2$. Each piece sees the other nucleus at distance at least $s/2$. The localization cost is $O(s^{-2})$ by the product rule, as in Sec.~\ref{profiles}. A one-center ground trial gives the upper bound.

\head{Slope at the crossing.}
Lieb and Simon proved monotonicity of the electronic energy with internuclear distance in the one-electron diatomic problem.\cite{LS} Lieb extended the comparison to increases of all pair distances for one electron and several nuclei.\cite{Lieb} For the kinetic comparison we give the reflection argument explicitly to keep track of the sign of the derivative.
At the nucleus $se_2$ reflect the outer half-space into the inner one across its boundary plane. Move the larger value of the positive ground orbital to the inner side in each reflected pair. The max and min rule for Sobolev functions keeps the total kinetic form unchanged and preserves the attraction to this nucleus. The other attraction is strictly larger on the inner side. Minimality therefore orders the ground orbital inward almost everywhere. The two values cannot agree almost everywhere, since reflection of the equation would give two unequal potentials acting on the same positive orbital.

For $s>0$ the two force contributions agree by symmetry. With $u$ the positive ground orbital,
\[
 b'(s)=-4\int \frac{x\cdot e_2-s}{|x-se_2|^3}\,u(x)^2\,dx>0 .
\]
Pairing the reflected points proves the sign. Consequently the crossing is unique and $e_A'(a_*)-e_B'(a_*)=4b'(4/a_*)/a_*^3>0$. The derivatives in $a$ equal $t_i$. This force formula only differentiates expectations at fixed orbitals before the variational squeeze of Sec.~\ref{analytic}.

Fix a compact interval $I=[a_-,a_+]\subset(0,\infty)$ about the crossing. Then $e_A<e_B$ at $a_-$ and $e_A>e_B$ at $a_+$. We keep $p,c$ fixed as in Table~\ref{tab:results}.
\sub{Form estimates and the reference orbital}\label{analytic}
All operator pairings on the form domain are interpreted as sesquilinear forms. Write $A[v]$ for the quadratic form of $A$ at $v$, without normalization.
Write
\[
 \D(f,g)=\iint f(x)g(y)|x-y|^{-1}\,dx\,dy,\qquad
 V_v=|v|^2*|\cdot|^{-1},\quad J_v=\D(|v|^2,|v|^2).
\]
For real densities the Coulomb form is positive semidefinite by its Fourier multiplier $4\pi/|\xi|^2$ (initially for smooth data, then by approximation). The estimates used here for products of $H^1$ functions follow from
\[
 \|v/|\cdot-X|\|_2\le2\|\nabla v\|_2,\qquad
 \int\frac{|v w|}{|x-X|}\,dx\le2\|\nabla v\|_2\|w\|_2 .
\]
For total scaled charge $Q$, completing a square gives $h\ge(a_-/2)T-4Q^2/a_-$ uniformly in $D$ for $a\in I$. The form difference for moving a unit charge $X$ to $Y$ is bounded in absolute value on $v,w$ by $4|X-Y|\|\nabla v\|_2\|\nabla w\|_2$ by the pointwise bound
\[
 \left|\frac1{|x-X|}-\frac1{|x-Y|}\right|
 \le\frac{|X-Y|}{|x-X||x-Y|}.
\] For a smooth compactly supported density, translating the integration variable and integrating by parts gives the force integral on differentiation. The force kernel is bounded in modulus by $|x-X|^{-2}$. Hardy bounds its pairing with $\bar v w$ by $4\|\nabla v\|_2\|\nabla w\|_2$, uniformly in $X$. The difference quotients obey the same bound. Approximation in $H^1$ thus passes the derivative formula and continuity in the center to every fixed orbital. For the operator $H_s$ defining $b(s)$ and its normalized positive orbital $u_s$, one has
\[
 (H_{s+h}-H_s)[u_{s+h}]\le b(s+h)-b(s)\le(H_{s+h}-H_s)[u_s].
\]
The kernel bound makes the difference quotients uniformly bounded as forms on $H^1$. The energies converge by testing in both directions and using the uniform gradient bound. Thus $u_{s+h}$ is a minimizing sequence at $s$. Spectral isolation and positivity imply $L^2$ convergence to $u_s$, then coercivity applied to the difference gives $H^1$ convergence. The two outer quotients therefore have the same limit from either side. Variation of $a$ works identically with difference quotient $T$.

We detail the form estimates used with the variational principle. In this setting the attractions are compact as forms relative to $1-\Delta$. On balls of radius $\rho$ about their singularities use $4\rho\|\nabla v\|_2^2$, and elsewhere use local compactness and decay. Adding a bounded potential vanishing at infinity keeps the essential spectrum $[0,\infty)$.\cite{Kato} The scalar ground level below zero is simple with a positive orbital. Indeed write the operator as $aT-V+U$ with $V$ the positive attraction and $U$ bounded and real. Taking the modulus preserves minimality. At energy $\mu$ a nonnegative minimizer $u$ satisfies $(aT+L)u=(L+\mu+V-U)u$. For large $L$ the right side is nonnegative, nonzero and in $L^2$ by Hardy. The free resolvent has a strictly positive kernel proportional to $\exp(-\sqrt{2L/a}\,|x|)/|x|$. Hence $u>0$ almost everywhere. Both parts of a sign-changing real minimizer would minimize with disjoint supports, which proves simplicity by real orthogonality. Here and below $V_v$ is bounded and vanishes at infinity by approximation using the displayed inequalities.

\head{Restricted minimum.}
Minimize $\mathcal F(v)=2\ip v{hv}+\lambda J_v$ on $\|v\|_2\le1$. The restricted infimum $F'_{\rm r}\le-\delta_0<0$ uniformly by testing with an isolated fragment ground orbital at $a_+$ for all sufficiently small $\lambda\ge0$. A minimizing sequence may be taken nonnegative, is bounded in $H^1$, and has a weak limit attaining the infimum by local compactness, the attraction estimate and Fatou on the nonnegative repulsion integrand after extracting almost everywhere convergence. At the limit $\ph$, $J_\ph$ is uniformly bounded by coercivity and Hardy. Take $\lambda$ small enough for $\lambda J_\ph<\delta_0/2$. The derivative of $\mathcal F(s\ph)$ at $s=1$ is $2(\mathcal F(\ph)+\lambda J_\ph)<0$. Hence $\|\ph\|_2=1$.

\sub{The Hartree operator}\label{tune}
The Euler equation at the restricted minimum and positivity give
\[
 k=h+\lambda V_\ph,\qquad k\ph=\mu\ph,\qquad
 \mu=\inf\sigma(k),\qquad F'_{\rm r}=\mathcal F(\ph)=2\mu-\lambda J_\ph .
\]
Indeed the Euler multiplier $\mu=(F'_{\rm r}+\lambda J_\ph)/2\le-\delta_0/4$. The nonnegative eigenfunction cannot be orthogonal to the positive ground orbital. The normalized minimizer is unique up to phase since for unit $v$
\begin{equation}\label{hartree}
 \mathcal F(v)-F'_{\rm r}=2\ip v{(k-\mu)v}+\lambda\D(|v|^2-\ph^2,|v|^2-\ph^2).
\end{equation}
This establishes the restricted minimum. Appendix~\ref{gram} compares it with all spinor determinants.

For finite $D$, the positive $\ph$ is continuous in $H^1$ as $(a,D,\lambda)$ varies. Nearby minimizers have uniformly bounded gradients and minimize asymptotically at the base point by the form estimates. By \eqref{hartree}, their squared mass orthogonal to the limiting orbital is bounded by the excess divided by twice the scalar gap at that point. Positivity fixes the phase. Coercivity upgrades the resulting $L^2$ convergence to $H^1$. Hardy applied to $(\ph'-\ph)(\ph'+\ph)$ then gives continuity of $V_\ph$ in supremum norm.

Let $\lev_j(k)$ be the spatial min--max levels with multiplicity and $\kappa=\lev_2(k)-\mu$.\cite{RS} At $a_+$ take a compactly supported negative trial on each fragment. For large $D$ the supports are disjoint. The other attraction lowers the energy and $\|V_\ph\|_\infty\le C_H$ by Hardy, so their span stays uniformly negative on $I$ for small $\lambda$. By Sec.~\ref{analytic} and continuity of $V_\ph$, $k$ varies continuously in form norm on $H^1$. After a common shift, coercivity bounds each change by a vanishing multiple of the shifted form. Min--max in both directions gives continuity of the levels and of $\kappa>0$.

Let $\eta$ be one for $x\cdot e_1\le D/3$, zero for $x\cdot e_1\ge 2D/3$, and linear between. Set
\[
 \mathfrak p=\int\eta\ph^2,\qquad \nu=\int(\eta-\mathfrak p)^2\ph^2,\qquad
 J_*=J_{u_A(a_*)}+J_{u_B(a_*)}.
\]
For each sufficiently large admissible $K$, seek one pair $(a,D)$ with
\begin{equation}\label{two}
                    \mathfrak p=p,\qquad \kappa\nu=\lambda \widehat Jr^2/c .
\end{equation}
The kinetic cost of the cutoff bounds $\kappa\nu$ uniformly in $a$, even when $\kappa$ alone stays large. Put $f=\eta-\mathfrak p$. Subtract the weak equation tested with $f^2\ph$ from the quadratic form at $f\ph$. Both tests lie in $H^1$, $f\ph\perp\ph$, and mixed gradients cancel. Thus
\begin{equation}\label{var}
 \kappa\nu\le(k-\mu)[f\ph]
       =\frac a2\int|\nabla\eta|^2\ph^2\le\frac{9a_+}{2D^2}.
\end{equation}

\sub{Separating the third orbital before tuning}\label{profiles}
Before translation, take all nuclei of each fragment to lie within distance $R_0$ of the origin. Write $h_i=aT-V_i$ for the isolated operators, using the translated frame for $B$ whenever the two fragments occur together. By simplicity, continuity of the two lowest min--max levels and compactness,
\[
 g_*=\min_{i=A,B,\ a\in I}\big(\lev_2(h_i)-e_i(a)\big)>0.
\]
This is an isolated-fragment gap. We need no uniform positive lower bound on $\kappa$. With $Q$ the total scaled charge, set for $D>3R_0$
\[
 f_A=\sin(\pi\eta/2),\quad f_B=\cos(\pi\eta/2),\qquad
 \err_D=\frac{Q}{D/3-R_0}+\frac{9\pi^2a_+}{8D^2}.
\]

\begin{lem}\label{local}
Let $e_-=\min_i e_i(a)$. For a scalar unit vector $w\in H^1$ write $f_iw=\alpha_i u_i(a)+z_i$ with $z_i\perp u_i(a)$. Then
\begin{equation}\label{profile}
 \sum_i(e_i-e_-)\|f_iw\|^2+\sum_i(h_i-e_i)[z_i]
       \le k[w]-e_-+\err_D .
\end{equation}
In particular
\[
 \lev_3(k)-\mu\ \ge\ g_*-\err_D-\lambda C_H .
\]
\end{lem}
\begin{proof}
Since $\sum_i f_i^2=1$, the product rule gives the IMS localization identity\cite{IMS}
\[
 aT[w]=\sum_i aT[f_iw]-\frac a2\int\sum_i|\nabla f_i|^2|w|^2.
\]
The sum of squared gradients is at most $9\pi^2/(4D^2)$. On the support of each cutoff the other attraction is bounded by $Q/(D/3-R_0)$. Drop the nonnegative Hartree potential and split each local form along its ground orbital. This proves \eqref{profile}.

Impose the two linear conditions $\alpha_A=\alpha_B=0$. Then $\sum_i\|z_i\|^2=1$ and the second sum is at least $g_*$. Min--max on this subspace of codimension at most two yields $\lev_3(k)\ge e_-+g_*-\err_D$. Testing $k$ on a lower isolated orbital gives $\mu\le e_-+\lambda C_H$.
\end{proof}

\sub{Choosing the population and the gap simultaneously}\label{tuningfaces}
For $w=\ph$ the right side of \eqref{profile} is at most $\err_D+\lambda C_H$. Since $1-\eta\le f_B$ and $\eta\le f_A$, Cauchy--Schwarz gives
\[
 (1-\mathfrak p)^2\le\frac{\err_D+\lambda C_H}{e_B-e_A}\quad(e_A<e_B),
 \qquad
 \mathfrak p^2\le\frac{\err_D+\lambda C_H}{e_A-e_B}\quad(e_B<e_A).
\]
Enlarge $D_0$ so that $h_0=15/(8a_+)-2/D_0>0$. On the strip $D\ge D_0$, $a\in I$, the function $\widehat J$ is bounded below by $h_0$ and is continuous and bounded above by isolation of the fragment ground state and Hardy's inequality. Choose $D_0$ large and $\lambda_0$ small enough for the preceding bounds and for
\[
 \err_{D_0}+\lambda_0 C_H<
 \min\{g_*/2,\ (1-p)^2(e_B-e_A)(a_-),\ p^2(e_A-e_B)(a_+)\}.
\]
For $D\ge D_0$, $0\le\lambda\le\lambda_0$ the population residual in \eqref{two} is positive at $a_-$ and negative at $a_+$. Simultaneously $\lev_3(k)-\mu\ge G:=g_*/2$ everywhere on this strip.

The mass integrals are continuous by $L^2$ continuity and bounded convergence. At $D_0,\lambda=0$, the product $\kappa\nu$ has a strictly positive minimum on $I$, since the orbital is positive and $\eta$ is nonconstant. Keep $D_0$ fixed. For each sufficiently large admissible $K$, set $\lambda=1/K$. The residual in the second equation of \eqref{two} is positive on $D=D_0$ by uniform continuity. Now choose $D_1=D_1(K)>D_0$ with $D_1^2>9a_+c/(2\lambda h_0r^2)$. By \eqref{var} this residual is negative throughout $D=D_1$.

Let $\pi$ denote coordinatewise projection onto $I\times[D_0,D_1]$. Brouwer's theorem gives a fixed point of
\[
 (a,D)\longmapsto\pi\big(a+\mathfrak p-p,\ D+\kappa\nu-\lambda \widehat Jr^2/c\big).
\]
On each face the corresponding coordinate moves strictly inward before projection and cannot project back to that face. The fixed point is interior and both residuals vanish.

\sub{Orbital convergence and the two-orbital matrices}\label{limit}
Take any sequence of roots of \eqref{two} with $D\ge D_0$ and $K\to\infty$. Bounded $D$ on a subsequence would contradict positivity of $\kappa\nu$ at finite separation and $\lambda=0$. Thus $D\to\infty$. The mass bounds with $\mathfrak p=p$ force $e_A-e_B\to0$, hence $a\to a_*$.

For any unit $w$ with $k[w]\le e_-+o(1)$, both sums in \eqref{profile} tend to zero. The second controls $g_*\sum_i\|z_i\|^2$. It also controls $\sum_i\|z_i\|_{H^1}^2$ up to a fixed factor, by combining this gap with $h_i-e_i\ge (a_-/2)T-4Q^2/a_-$. Consequently
\[
 w=\sum_i f_i(\alpha_i u_i(a)+z_i)
   =\sum_i\alpha_i u_i(a_*)+o_{H^1}(1).
\]
Indeed $|\alpha_i|\le1$, the cutoff multipliers are uniformly bounded on $H^1$, and the tails of $u_i(a)$ in their own frames are uniformly small by compactness of their $H^1$ parameter images. Each $f_i$ equals one within radius $D/3$ of its center.

Apply this to $\ph$. The transition strip has vanishing mass, so $r^2-\nu=\int\eta(1-\eta)\ph^2\to0$. Since $\widehat J\to J_*$, \eqref{two} gives
\begin{equation}\label{ratio}
       \kappa\to0,\qquad \lambda/\kappa\to c/J_* .
\end{equation}
Now $\mu+\kappa\le e_-+o(1)$, and $\lev_3(k)-(\mu+\kappa)\ge G-\kappa>G/2$ eventually. Thus the second level is simple. Apply the same expansion to its real orbital $\chi$, oriented to have positive overlap with the translated $u_B(a_*)$. In the fragment frame the columns for $(\ph,\chi)$ converge to
\[
 U=\begin{pmatrix}\sqrt p&-\sqrt{1-p}\\
                       \sqrt{1-p}&\sqrt p\end{pmatrix}.
\]
Indeed the fragment orbitals become orthogonal under separation. Positivity and $\mathfrak p=p$ determine column one, and orthogonality determines the second up to the indicated sign. In particular the overlap used for orientation stays away from zero.

\head{Energy and kinetic matrices.}
Let $P$ be the scalar projection onto $(\ph,\chi)$. Matrices in this basis use
\[
 N=\begin{pmatrix}0&0\\0&1\end{pmatrix},\qquad
 P_A=U^t\begin{pmatrix}1&0\\0&0\end{pmatrix}U,\qquad
 L=P_A-p\Id=\begin{pmatrix}0&-r\\-r&-z\end{pmatrix}.
\]
Here $N,L$ represent the same operators as in Eq.~\eqref{sites}, now in the eigenbasis of $k$. The energy matrix $P(k-\mu)P/\kappa=N$ is exact on its range. The kinetic matrix tends to $t_B\Id+(t_A-t_B)P_A$. For the Coulomb calculation let $W_\ph=W-\vphi(1)-\vphi(2)+J_\ph$. On the product of the two low spaces,
\begin{equation}\label{lowmat}
    (P\otimes P) W_\ph(P\otimes P)\ \longrightarrow\ J_* L\otimes L ,
    \qquad J:=\D(\ph\chi,\ph\chi)\to J_* r^2 .
\end{equation}
For the limiting profiles, the matrix of orbital products is $u_A^2 P_A+u_B^2(\Id-P_A)$. Subtracting $\ph^2\Id$ gives $(u_A^2-u_B^2)L$. More explicitly, for $w=(\ph,\chi)$ the $ij,kl$ entry equals $\D(w_i w_k-\delta_{ik}\ph^2,w_j w_l-\delta_{jl}\ph^2)$ by expansion and orthonormality. To justify dropping mixed terms, approximate the two fixed orbitals in $H^1$ by compactly supported ones. Mixed products then vanish and cross attractions are $O(1/D)$. The Hardy bounds control the replacement uniformly, as well as the kinetic cross terms. Only the energy comparison requires division by $\kappa$. Its one-body part is already diagonal and exact, and its centered interaction carries the bounded factor $\lambda/\kappa$. Thus convergence of the orbital profiles suffices without a rate relative to the closing gap.

\section{Global minimality over complex spinors}\label{gram}
\begin{prop}The closed shell is the unique global HF occupied subspace under Eq.~\eqref{test}. This condition holds eventually at the roots of Proposition A for both positive stability margins.\end{prop}
We hold the nuclear field fixed and compare the closed shell with arbitrary spinor determinants. Let $\ph,\chi$ be real orthonormal ground and lowest excited orbitals of $k$, with eigenvalues $\mu,\mu+\kappa$ and $k-\mu\ge G>0$ on their common complement. Put $M=2(\|\nabla\ph\|_2^2+\|\nabla\chi\|_2^2)^{1/2}$ and $J=\D(\ph\chi,\ph\chi)$. The reference occupies both spins of $\ph$ and has energy $F'_{\rm r}$. A sufficient test for this occupied subspace to be the unique global minimizer is
\begin{equation}\label{test}
 \alpha=\kappa-2\lambda J>0,\quad \beta=G-16\lambda M>0,\qquad
                        \alpha\beta>(15\lambda M)^2 .
\end{equation}
We derive the test for arbitrary spinors in the continuum.

Write the two occupied spinors as the columns of a $2\times2$ matrix $\Psi(x)$ with $\int\Psi^*\Psi=\Id$. For Hermitian matrix fields with $L^1\cap L^3$ entries put
\[
 \B(X,Y)=\frac12\iint
 \frac{\tr X(x)\tr Y(y)-\tr(X(x)Y(y))}{|x-y|}\,dx\,dy .
\]
This symmetric real bilinear form gives the determinant repulsion at $X=Y=\Psi^*\Psi$ by direct expansion of the antisymmetrized product. It is nonnegative for two pointwise positive semidefinite fields, since $\tr(X)\Id-X$ is then positive semidefinite. With $|X|$ the Frobenius norm, the integrand numerator is at most $|X(x)|\,|Y(y)|$ in absolute value since $|\tr(X)\Id-X|=|X|$.

\head{Exact subtraction.}
Set $Z=\Psi^*\Psi-\ph^2\Id$. If $\mathcal E(\Psi)$ is the determinant energy, expanding gives
\begin{equation}\label{energy}
 \mathcal E(\Psi)-F'_{\rm r}=\sum_{j=1}^2\ip{\psi_j}{(k-\mu)\psi_j}+\lambda\B(Z,Z).
\end{equation}
In fact $2\B(\ph^2\Id,\Psi^*\Psi)=\int V_\ph\tr(\Psi^*\Psi)$ and $\B(\ph^2\Id,\ph^2\Id)=J_\ph$.
Decompose
\[
 \Psi=\ph U_0+\chi U_1+\mathsf{R},\qquad U_0^*U_0+U_1^*U_1+C=\Id,\quad C=\int \mathsf{R}^*\mathsf{R} .
\]
Here $U_0,U_1$ are constant spin matrices and each component of $\mathsf{R}$ is orthogonal to both low orbitals. Write $u=|U_1|$, $v=\|\,|\mathsf{R}|\,\|_2$, so $u^2+v^2\le2$. The one-body cost is at least $\kappa u^2+Gv^2$ by spectral orthogonality. From now on $u,v$ denote just these nonnegative numbers in the spin comparison.

\sub{Spin variations in the low space}\label{lowgram}
Let $f=\chi^2-\ph^2$ and $g=\ph\chi$. Separate
\[
 Z=Z_0+Y+C_{\mathsf{R}},\qquad
 Z_0=f U_1^*U_1+g(U_0^*U_1+U_1^*U_0),\qquad C_{\mathsf{R}}=\mathsf{R}^*\mathsf{R} ,
\]
where $Y=(\ph U_0+\chi U_1)^*\mathsf{R}+\mathsf{R}^*(\ph U_0+\chi U_1)-\ph^2 C$. This equality retains the mass missing from the low orbitals.
\begin{lem}\label{det}
For all such columns, $\B(Z_0,Z_0)\ge -2J u^2$.
\end{lem}
\begin{proof}
Rotate the two occupied columns by a constant unitary to make the columns of $U_1$ orthogonal, $x b_1,y b_2$ with $x,y\ge0$, completing zero columns to an orthonormal spin basis $b_1,b_2$. This choice also covers $xy=0$. Put $c_{ij}=\ip{(U_0)_i}{b_j}$ with $(U_0)_i$ column $i$, inner product linear on the right, $a_1=\Re c_{11},a_2=\Re c_{22}$. Thus
\[
 a_1^2+|c_{12}|^2\le1-x^2,\qquad a_2^2+|c_{21}|^2\le1-y^2.
\]
The two diagonal entries of $Z_0$ are $x^2 f+2xa_1 g$, $y^2 f+2ya_2 g$. The upper off-diagonal is $(y c_{12}+x\overline{c_{21}})g$. Pair the two diagonal entries and subtract the Coulomb square of the off-diagonal. Writing $\|w\|_{\D}^2=\D(w,w)$ for real functions gives
\begin{align*}
 \B(Z_0,Z_0)
   &=\|xy f+(y a_1+x a_2)g\|_{\D}^2\\
   &\quad-J\left((y a_1-x a_2)^2+
                         |y c_{12}+x\overline{c_{21}}|^2\right)\\
   &\ge-2J\,[y^2(1-x^2)+x^2(1-y^2)]\ge-2J u^2 .
\end{align*}
\end{proof}

\head{Why the factor two matters.}
Choose spatial factors $s\ph+t\chi$ and $s\ph-t\chi$ with opposite spins and $s^2+t^2=1$. The two diagonal entries of $Z$ are $t^2 f\pm 2stg$, with vanishing off-diagonal. Their Coulomb pairing is $t^4\D(f,f)-4s^2t^2J$, so the energy excess is
\begin{equation}\label{opposite}
 2(\kappa-2\lambda J)t^2+\lambda\big(\D(f,f)+4J\big)t^4 .
\end{equation}
Thus $\kappa<2\lambda J$ rules out minimality, even locally. The same quadratic coefficient in Lemma~\ref{det} controls the entire low sector, including noncollinear spins and competitors orthogonal to the reference.

\sub{All higher orbitals}\label{high}
For a matrix field $X$ let $L_X=\int |X|$ and $P_X=\sup_y\int |X(x)|/|x-y|\,dx$. Then $|\B(X,Y)|\le P_X L_Y/2$. Set $\omega=(\ph^2+\chi^2)^{1/2}$. We have $\|\omega\|_2=\sqrt2$, $\|\omega/|\cdot-y|\|_2\le M$ for every center $y$ and $\|\ph U_0+\chi U_1\|_{\op}\le \omega$ pointwise by the column constraint. In particular
\begin{align*}
 |Z_0|&\le (u^2+u)\omega^2\le3u \omega^2,& P_{Z_0}&\le 5Mu,\\
 |Y|&\le 2\omega|\mathsf{R}|+\ph^2 v^2,& L_Y&\le 2\sqrt2v+v^2\le 5v,\\
 L_{C_{\mathsf{R}}}&\le v^2,& P_Y&\le 2Mv+Mv^2\le4Mv .
\end{align*}
For the bound on the low part use $|U_1^*U_1|\le u^2$, $|U_0^*U_1|\le u$, $2|\ph\chi|\le\omega^2$. Using the unrounded bounds gives $L_Y+L_{C_{\mathsf{R}}}\le 2\sqrt2 v+2v^2\le 6v$ and $L_Y/2+L_{C_{\mathsf{R}}}\le\sqrt2v+3v^2/2\le4v$. The possibly large Coulomb potential of $C_{\mathsf{R}}$ need never be estimated, since $\B(C_{\mathsf{R}},C_{\mathsf{R}})\ge0$. Consequently
\begin{align*}
 \B(Z,Z)&\ge \B(Z_0,Z_0)-P_{Z_0}(L_Y+L_{C_{\mathsf{R}}})-P_Y(L_Y/2+L_{C_{\mathsf{R}}})\\
 &\ge -2J u^2-30 Muv-16 M v^2 .
\end{align*}
Every pairing exists by Hardy for each finite-kinetic competitor. The displayed lower bound is independent of its gradient. By \eqref{energy},
\begin{equation}\label{fullbound}
 \mathcal E(\Psi)-F'_{\rm r}\ge
      (\kappa-2\lambda J)u^2-30\lambda Muv+(G-16\lambda M)v^2 .
\end{equation}
The quadratic form is positive definite under \eqref{test}. The smaller eigenvalue of the coefficient matrix is at least $(\alpha\beta-(15\lambda M)^2)/(\alpha+\beta)$ by the determinant and trace. Equality of the two energies then requires $u=v=0$, so $U_0$ is unitary and the occupied subspace is exactly the reference. This proves existence and uniqueness of the global minimizing subspace directly, and identifies $F'_{\rm r}$ with $F'$.

\head{Application.}
By Secs.~\ref{profiles}--\ref{limit}, $G$ is uniformly positive and $M$ is uniformly bounded. We have
\[
          \frac{\alpha}{\kappa}\to1-2cr^2>0,\qquad
          \lambda^2/\kappa\to0 .
\]
Thus \eqref{test} holds eventually. The HF kinetic expectation in scaled units tends to $2(pt_A+(1-p)t_B)$. Equation \eqref{hartree} and positivity give invariance of $\ph$ under every spatial symmetry. The reference is a singlet.
For example, put $m_0=1-2cR>0$. Once $M\le M_0$, a common lower bound $G$ is in force and $\alpha/\kappa\ge m_0/2$, it suffices to have
\[
 K>\max\{32M_0/G,\ 900cM_0^2/(m_0h_0G)\}.
\]
Indeed $\nu\le R$ gives $\kappa\ge\lambda h_0/c$ and the first inequality gives $\beta>G/2$. This conditional estimate requires uniform inputs along the tuned roots. The size of the constants matters. With the T-basis inputs at the five roots in Table~\ref{series} (Table~S9), $G$ ranges from $0.233$ to $0.241$ and $M$ from $0.794$ to $0.821$. Then $\beta<0$ through $K=32$. Even at $K=128$, $\alpha\beta/(15\lambda M)^2$ is only $0.0023$. This comparison diagnoses the weakness of the sufficient condition. It gives no continuum threshold.

\section{Reduction of the interacting continuum problem}\label{exact}
\begin{prop}Along the sequences in Proposition A, the interacting ground state is eventually a nondegenerate singlet. Its correlation energy satisfies $(F-E)/b_K\to s$, with transfer $\Delta$ in Eq.~\eqref{loss} and kinetic difference in Eq.~\eqref{inversion}.\end{prop}
On the two-electron space we have the exact form identity
\begin{equation}\label{centered}
 H-F'=(k-\mu)(1)+(k-\mu)(2)+\lambda W_\ph .
\end{equation}
The constant $J_\ph$ in $W_\ph$ is counted once. In particular $W_\ph\ge-2\|\vphi\|_\infty$, uniformly bounded below. Let $\mathbb P$ denote $P\otimes P$ extended to spin and restricted to antisymmetric vectors. Its range has dimension $\binom42=6$. On its complement the positive one-body sum $S=(k-\mu)(1)+(k-\mu)(2)$ is at least $G$. Thus $H-F'$ on that complement is at least $G/2$ for large $K$. The reference trial gives infimum at most zero. The spectral subspace of $H-F'$ below $G/2$ is nonempty and has dimension at most six since it intersects $\ker\mathbb P$ trivially. Thus the bottom is an isolated eigenvalue.

\head{Kinetic energy outside the two-orbital space.}
For a normalized state $\Xi$ with scaled energy at most $F'+\epsilon_K$, $0\le\epsilon_K=O(\kappa)$, write $\xi=(1-\mathbb P)\Xi$. Since $S$ is nonnegative and commutes with $\mathbb P$,
\[
 G\|\xi\|_2^2\le\ip{\xi}{S\xi}\le\ip{\Xi}{S\Xi}
       \le 2\lambda\|\vphi\|_\infty+\epsilon_K .
\]
Since the total scaled charge $Q$ is fixed, Hardy and completion of the square give $k\ge(a/2)T-4Q^2/a$. Thus for $\T=T_1+T_2$,
\[
  \tfrac{a_-}2\T[\xi]\le S[\xi]+(8Q^2/a_-)\|\xi\|^2
  \le (1+8Q^2/(a_-G)) S[\xi].
\]
Together with the analogous inequality for $\Xi$ this gives $\|\xi\|_{H^1}^2=O(\lambda)$ and $\|\Xi\|_{H^1}=O(1)$. In particular the kinetic cross terms are $O(\sqrt{\lambda})$ by form Cauchy--Schwarz. The expectation of $W_\ph$ changes by $O(\sqrt\lambda)$ on replacing $\Xi$ by $\mathbb P\Xi$, since $\|W\Xi\|_2\le2\|\nabla_1\Xi\|_2$ by Hardy and the same bound holds for the projected vector.

\head{Convergence of the ground states.}
In the low coordinates of Sec.~\ref{limit}, the compression of $(H-F')/\kappa$ tends to
\begin{equation}\label{model}
       \K=N\otimes\Id+\Id\otimes N+cL\otimes L
\end{equation}
with identity on spin understood. For a sequence of exact ground vectors, identify each low subspace with $\C^6$ in the moving orbital basis. The low coordinates have a convergent subsequence, with limit $y$ of norm one since $\|\xi\|^2=O(\lambda)$. The estimate $S[\xi]=O(\lambda)$ alone would allow an order-one contribution after division by $\kappa$. Since $\ip\xi{S\xi}/\kappa\ge0$, discarding it gives a lower bound. More precisely, for the low coordinate vector $y_K$ and the exact ground energy $E'$,
\[
  \frac{E'-F'}{\kappa}\ge
  \K[y_K]-o(1)-O\big((\lambda/\kappa)\sqrt\lambda\big).
\]
Here the $o(1)$ uses \eqref{ratio} and \eqref{lowmat}. The second error also vanishes. Conversely, lift any fixed unit vector $v\in\C^6$ to the true low subspace at each $K$. Its scaled energy tends to $\K[v]$, so $\K[y]\le\liminf(E'-F')/\kappa\le\limsup(E'-F')/\kappa\le\K[v]$ along the subsequence. Thus every limit minimizes \eqref{model}. The gradient estimate above gives convergence of the kinetic expectation along this subsequence to the expectation in $y$ of the sum of the two limiting one-body kinetic operators of Sec.~\ref{limit}.

\sub{The direction of the charge transfer}\label{sign}
Write $d=cr^2$, $h_{\rm mix}=crz$. Triplets have energy $1-d>0$ in \eqref{model}. In the singlet sector use the ordered spatial basis $\ph\ph$, $(\ph\chi+\chi\ph)/\sqrt2$, $\chi\chi$, with spin suppressed. The matrix is
\begin{equation}\label{singlet}
 \begin{pmatrix}
   0&0&d\\
   0&1+d&\sqrt2 h_{\rm mix}\\
   d&\sqrt2 h_{\rm mix}&2+cz^2
 \end{pmatrix}.
\end{equation}
Its lowest level $-s$ is negative by the outer coordinates. Any negative eigenvalue has an eigenvector $(X_0,\sqrt2 X_1,-1)$ after rescaling, since a vanishing third entry would give nonnegative energy. Its equations give
\begin{equation}\label{root}
 X_0=d/s,\qquad X_1=h_{\rm mix}/(1+d+s),\qquad
 \mathcal R(s):=d^2/s+2h_{\rm mix}^2/(1+d+s)-2-cz^2-s=0 .
\end{equation}
The residual is strictly decreasing from $+\infty$ to $-\infty$ on the positive axis, and $\mathcal R(d)=-2-cz^2/(1+2d)<0$. Thus the lowest level is simple and $0<s<d$. Since $1/2<p<1$ and $c>0$, we have $z>0$ and $h_{\rm mix}>0$. In particular $X_0>1$ and $X_1>0$.

The limiting number operator on the atomic fragment is $P_A\otimes\Id+\Id\otimes P_A$, as follows by testing the cutoff $\eta$ on the two profiles. The reference has mean $2p$ at each root. For the exact state its decrease is the negative expectation of $L\otimes\Id+\Id\otimes L$. Indeed the limiting one-body density matrix is $2CC^*$ with $C=\bigl(\begin{smallmatrix}X_0&X_1\\ X_1&-1\end{smallmatrix}\bigr)/\sqrt{X_0^2+2X_1^2+1}$. Taking $-\tr(2LCC^*)$ gives
\begin{equation}\label{loss}
 \Delta=\frac{4rX_1(X_0-1)+2z(X_1^2+1)}{X_0^2+2X_1^2+1}>0 .
\end{equation}
If degeneracy persisted for arbitrarily large $K$, two orthogonal ground vectors would yield orthogonal minima of \eqref{model}. Hence the ground state is nondegenerate and carries a one-dimensional representation of spin $\mathrm{SU}(2)$, necessarily a singlet. The spatial part can be replaced by its modulus by the kinetic form inequality, so simplicity gives a nonnegative choice, fixed by every spatial symmetry.

Restoring physical units gives
\begin{equation}\label{result}
 \frac{T_{\HF}-T_{\ex}}{K^2}\ \longrightarrow\
       a_*^2(t_A-t_B)\Delta>0,\qquad
 \frac{T_{\HF}}{K^2}\ \longrightarrow\ 2a_*^2(pt_A+(1-p)t_B)>0 .
\end{equation}

All choices of roots in the strip obey the same limits since every subsequence admits the preceding reduction. In particular $\mu\to-9/(2a_*)$ by Eq.~\eqref{profile} and an isolated trial. As $F'=2\mu-\lambda J_\ph$ and $(F'-E')/\kappa\to s$, we obtain
\begin{equation}\label{scaleF}
 E/K^2,F/K^2\to-9,\qquad (F-E)/K\to a_*sJ_*/c .
\end{equation}
Here $E,F$ are again physical energies.

\section{The two constrained minima}\label{app:cost}
\begin{prop}Under the hypotheses of Theorem~1, $(E_j-F)/b_K\to e_j$ for the two scalar minima of Eqs.~\eqref{chord} and \eqref{arc}. Allowing any vanishing $L^1$ density error gives Eq.~\eqref{relax}.\end{prop}

By Appendix~\ref{gram}, the Hartree--Fock density in scaled coordinates is \(2\phi^2\), and its mean population is \(2p\). Both searches therefore admit the Hartree--Fock state. The population constraint fixes the expectation of \(\eta(x)+\eta(y)\), with \(\eta\) as in Appendix~\ref{appA}.

\subsection{Ensembles and the limiting pair law}

For a spectral decomposition of an ensemble, form the pointwise Hilbert norm \(g(x,y)\) of its spatial amplitudes over the spin and mixture labels, with each amplitude weighted by the square root of its mixture weight. The function \(g\) is nonnegative, symmetric, and normalized in \(L^2\). Its square is the spin-summed ensemble pair density. The weak gradient inequality for the Hilbert norm gives a kinetic energy at most that of the ensemble.\cite{Analysis} For a countable ensemble the inequality follows by truncation and lower semicontinuity in \(H^1\). Multiplication by a normalized spin singlet gives an admissible pure state with the same potential energy and the same constraint values. We may thus use nonnegative symmetric amplitudes for lower bounds. Real symmetric amplitudes of either sign are admissible for upper bounds.

Use the scaled form identity
\[
 (H-F')[g]=S[g]+\lambda W_\phi[g],
 \qquad S=(k-\mu)_1+(k-\mu)_2 .
\]
Here brackets denote quadratic-form expectations. Choose constrained near minimizers within \(o(\kappa)\) in scaled energy. Since \(W_\phi\) is bounded below uniformly and \(\lambda=O(\kappa)\), Hartree--Fock feasibility gives \(S[g]=O(\kappa)\). In this appendix let \(P\) be the two-particle projection onto the low spatial orbital space in both coordinates. The estimates of Appendix~\ref{exact} give
\[
 \|(1-P)g\|_{H^1}^2=O(\kappa),\qquad
 \lambda\bigl(W_\phi[g]-W_\phi[Pg]\bigr)
 =o(\kappa).
\]
The high-orbital contribution to \(S\) is nonnegative.

Along a subsequence attaining a lower limit, extract the limiting matrix \(\mathsf{M}\) of the coefficients of \(Pg\) in the product basis of \(\ell_A,\ell_B\). Testing \(g\) against products of the nonnegative translated profiles \(A,B\) gives \(\mathsf{M}_{ij}\geq0\). In the half-spaces \(I_A,I_B\) on the atomic and pair sides of \(x\cdot e_1=D/2\), respectively, the probability of \(I_i\times I_j\) tends to \(\mathsf{M}_{ij}^2\), since the opposite-side profile tails tend to zero. The weight \(\eta\) gives the same limiting marginal as \(1_{I_A}\), by localization of the profiles. Either constraint thus gives marginal weights \(p_A=p\) and \(p_B=q\). Symmetry yields
\begin{equation}\label{law}
 \mathsf{M}=\begin{pmatrix}
 \sqrt{p-u}&\sqrt{u}\\
 \sqrt{u}&\sqrt{q-u}
 \end{pmatrix},
 \qquad 0\leq u\leq q .
\end{equation}
The opposite-fragment probability tends to \(2u\). Write \(v_i=\mathsf{M}_{i\cdot}/\sqrt{p_i}\) for the unit rows. Their dot product is \(C(u)\). The centered interaction estimate of Appendix~\ref{exact} gives
\[
 \frac{\lambda}{\kappa}W_\phi[g]
 \longrightarrow c\bigl[(p-u)-p^2\bigr]=c(R-u).
\]
This uses the limiting pair law and the \(o(\kappa)\) scaled projection error in the interaction.

\subsection{Exact mean population}

The low-orbital compression of \(S/\kappa\) gives
\[
 \begin{aligned}
 \liminf \frac{S[g]}{\kappa}
 &\geq 2\|\sqrt q\,\mathsf{M}_{A\cdot}-\sqrt p\,\mathsf{M}_{B\cdot}\|^2\\
 &=4R\bigl(1-C(u)\bigr).
 \end{aligned}
\]
For recovery, diagonalize the compression of \(\eta\) to the span of \(\ell_A,\ell_B\). Its eigenvalues \(\tau_A,\tau_B\) tend to \(1,0\), and the corresponding eigenvectors can be signed to approach \(\ell_A,\ell_B\) in \(L^2\). At fixed \(R<u<q\), use the matrix above in this eigenbasis, replacing \(p\) by
\[
 \widetilde p=\frac{p-\tau_B}{\tau_A-\tau_B}
\]
and \(q\) by \(1-\widetilde p\). The square roots are defined for all sufficiently large \(K\) because \(\widetilde p\to p\). The amplitude is normalized and has exact mean \(2p\), since \(\tau_A\widetilde p+\tau_B(1-\widetilde p)=p\). The basis rotation is within the low space, where \(S/\kappa\) is bounded. The coefficients in the localized basis converge to \(\mathsf{M}\), so the scaled cost tends to \(4R(1-C(u))+c(R-u)\).

\subsection{Angular lower bound at exact density}

We use the conditional probabilities and weighted spectral inequality shared with the companion study.\cite{companion} The companion bounds kinetic correlation at the interacting density $n$ using its Kohn--Sham gap. Here the gap belongs to the Hartree operator $k$, and the angle varies in the minimization of the interacting energy. We derive the estimate in the form domain used for the matching trial below.

Set \(d\nu=\phi^2\,dx\) and
\[
 \mathcal D_\nu(t)=\frac a2\int|\nabla t|^2\,d\nu .
\]
The ground-state transform for the Hartree operator \(k\) and its spectral gap give
\begin{equation}\label{transform}
 (k-\mu)[\phi t]=\mathcal D_\nu(t)
 \geq \kappa\operatorname{Var}_\nu(t).
\end{equation}
For the form-domain justification, Hardy's inequality and the orbital equation give \(\phi\in H^2\). The shifted positive resolvent representation gives a continuous, strictly positive representative. On compact sets, \(\phi\) and its reciprocal are bounded with gradients locally in \(L^6\), and multiplication by either preserves local \(H^1\). Testing the equation for \(\phi\) with \(\phi t^2\) proves the transform for smooth compactly supported \(t\). Approximation extends it to compactly supported \(H^1\) multipliers. For \(v\in H^1\), approximate \(v\) in \(H^1\) by compactly supported functions \(v_n\). The transform on differences makes the gradients of \(v_n/\phi\) Cauchy in the weighted space, and local convergence identifies their limit as \(\nabla(v/\phi)\). Conversely, bounded locally Sobolev \(t\) of finite weighted gradient satisfies \(\phi t\in H^1\) by the product rule.

Put \(f(x,y)=g(x,y)/[\phi(x)\phi(y)]\). Slicing the transform and using symmetry gives
\[
 S[g]=a\iint|\nabla_x f(x,y)|^2\,d\nu(x)d\nu(y).
\]
The rows \(f(x,\cdot)\) are locally \(H^1\) in \(x\) with values in \(L^2(d\nu(y))\), by the sliced gradient estimate and local positivity of \(\phi\). Exact density gives unit row norm almost everywhere. Define \(\alpha\in[0,\pi/2]\) by
\[
  \bigl(\|1_{I_A}f(x,\cdot)\|,\|1_{I_B}f(x,\cdot)\|\bigr)
  =(\cos\alpha(x),\sin\alpha(x)),
\]
where the norms use \(d\nu(y)\). The norm inequality used here follows by differentiating $(\|U\|^2+\epsilon^2)^{1/2}$ for each restricted row $U$, applying Cauchy--Schwarz and passing to the limit. The angle has a smooth branch near the closed quadrant arc. Differentiating the restricted norms by the Hilbert norm inequality and using the unit-circle parametrization gives
\[
 |\nabla\alpha(x)|^2
 \leq\int|\nabla_x f(x,y)|^2\,d\nu(y).
\]
The bounded angle \(\alpha\) is in the transform domain by the product rule above. Consequently,
\begin{equation}\label{angle}
 \frac{S[g]}{\kappa}\geq 2\operatorname{Var}_\nu(\alpha).
\end{equation}

On \(I_i\times I_j\), the step function with value \(\mathsf{M}_{ij}/\sqrt{p_i p_j}\) approximates \(f\) in weighted \(L^2\). Indeed, after multiplication by \(\phi(x)\phi(y)\), this is the product-basis approximation to \(g\), using \(1_{I_A}\phi=\sqrt p\,A+o_{L^2}(1)\) and \(1_{I_B}\phi=\sqrt q\,B+o_{L^2}(1)\). Restricted row norms contract the error and the step row norms tend to the entries of \(v_i\) on \(I_i\). Angle differences on the arc are bounded by a constant times chord distances. Thus \(\alpha\) converges in weighted \(L^2\) to the step angles of \(v_A,v_B\), whose separation is \(\theta(u)\). Since \(\nu(I_i)\to p_i\), the variance tends to \(R\theta(u)^2\).

\subsection{Exact density recovery}

Fix \(R<u<q\). Let \(\alpha_i\) be the angle of \(v_i\) and set \(\delta=\alpha_B-\alpha_A\), so \(|\delta|=\theta(u)\). Define
\[
 w=q+\sqrt R\,\chi/\phi,\qquad
 \zeta=\begin{pmatrix}
 \cos(\alpha_A+\delta w)\\
 \sin(\alpha_A+\delta w)
 \end{pmatrix}.
\]
The transform and the eigenvalue of \(\chi\) give \(\mathcal D_\nu(w)=R\kappa\) exactly. Also \(w\phi=\sqrt q\,\ell_B\), so \(w\) approaches \(1_{I_B}\) in weighted \(L^2\). Hence \(\zeta\) approaches \(v_i^T\) on \(I_i\) in the same norm. Set
\[
 \mathsf{B}=\int\zeta\zeta^T\,d\nu,\qquad
 \mathsf{Y}=\mathsf{B}^{-1/2}(P_+-P_-),
\]
where \(P_+,P_-\) project onto the larger and smaller eigenvalues of \(\mathsf{B}\). Indeed \(\mathsf{B}\to\sum_i p_i v_i^T v_i=\mathsf{M}^2\). Because \(\det \mathsf{M}<0\) and \(\operatorname{tr}\mathsf{M}>0\), the eigenvalues of \(\mathsf{M}^2\) are positive and distinct, with the larger coming from the positive eigenvalue of \(\mathsf{M}\). Thus \(\mathsf{Y}\) is real symmetric for sufficiently large \(K\), \(\mathsf{Y} \mathsf{B} \mathsf{Y}=I\), and \(\mathsf{Y}\to \mathsf{M}^{-1}\). The negative projector sign supplies the reciprocal of the negative eigenvalue of \(\mathsf{M}\).

Use the symmetric singlet amplitude
\begin{equation}\label{recover}
 g_K(x,y)=\phi(x)\phi(y)\zeta(x)^T \mathsf{Y}\zeta(y).
\end{equation}
The ratio $\chi/\phi$ belongs locally to $H^1$ by local regularity and strict positivity of $\phi$. Although $w$ need not be bounded, $|\zeta|=1$. The Sobolev chain rule gives $|\nabla \zeta|^2=\delta^2|\nabla w|^2$ almost everywhere. Consequently $\nabla(\phi \zeta_j)=\zeta_j\nabla\phi+\phi\nabla \zeta_j$ is square integrable. Integration of the squared kernel against \(d\nu(y)\) gives \(\zeta(x)^T \mathsf{Y} \mathsf{B} \mathsf{Y} \zeta(x)=1\) almost everywhere. This gives the exact density and normalization. For the conditional row $r_x(y)=\zeta(x)^T\mathsf{Y}\zeta(y)$, differentiation in $x_j$ acts only on $\zeta(x)$, since $\mathsf{Y}$ is independent of $x$. Thus
\[
 \int |\partial_{x_j}r_x(y)|^2\,d\nu(y)
 =(\partial_j \zeta(x))^T\mathsf{Y}\mathsf{B}\mathsf{Y}\,\partial_j \zeta(x)
 =|\partial_j \zeta(x)|^2 .
\]
Summing over $j$ and using symmetry to include the equal contribution from the other electron gives
\begin{equation}\label{saturate}
 \begin{aligned}
 S[g_K]&=a\int|\nabla \zeta|^2\,d\nu\\
 &=2\delta^2\mathcal D_\nu(w)=2\kappa R\theta(u)^2.
 \end{aligned}
\end{equation}
The limiting step kernel has entries \(v_i\mathsf{M}^{-1}v_j^T=\mathsf{M}_{ij}/\sqrt{p_i p_j}\). The trial therefore has the required limiting orbital coefficients. Its \(S\) bound permits the same interaction estimate from Appendix~\ref{exact}, giving the scaled cost \(2R\theta(u)^2+c(R-u)\) in the limit.

\subsection{The infima and their strict ordering}

The function \(C\) is strictly concave in the interior and attains its maximum \(1\) at \(R\). As a function of \(x=1-C\), the half squared angle has derivative \(\theta/\sin\theta\), increasing with \(x\) and equal to \(1\) at zero by continuity. Both objectives are strictly convex. They are nonnegative on \(u\leq R\), have derivative \(-c\) at \(R\), and have derivative tending to positive infinity at \(q\). Their unique minimizers thus lie in \((R,q)\) and their values are negative. Recovery at those fixed minimizers and the lower bounds prove
\[
 \frac{E_j-F}{b_K}\longrightarrow e_j,\qquad
 b_K=aK^2\kappa,\qquad j=\mathrm{pop},m .
\]

Evaluating the population objective at the angular minimizer gives \(e_{\rm pop}<e_m\), since \(2(1-\cos\theta)<\theta^2\) there. The lowest two-site singlet is simple because the negative hopping connects all three symmetric configurations. The triplet energy \(1-cR\) is positive, and the Hartree--Fock product has zero two-site cost. The strict population transfer \(\Delta>0\) from Appendix~\ref{exact} excludes the unique ground state from the compact two-site set with marginal \(p\). Hence \(-s<e_{\rm pop}<e_m<0\). The unconstrained compression and lift give \((F-E)/b_K\to s\), so \(\Lambda_j=1+e_j/s\) and \(0<\Lambda_{\rm pop}<\Lambda_m<1\). The finite-\(K\) fractions obey the same strict ordering eventually along both sequences.

The population recovery trials have densities approaching \(2\phi^2\) in \(L^1\). Their localized squares carry the limiting weights \(p,q\), and the off-site product vanishes in \(L^1\). Conversely, a density error tending to zero in \(L^1\) forces the correct limiting population because \(\eta\) is bounded. The population lower bound therefore applies to sequences with bounded scaled cost and vanishing density error. Under this relaxation the optimal limiting cost is \(e_{\rm pop}\). Exact density fixes the row norm throughout the transition region, where the angular gradient contributes at order \(\kappa\) in scaled energy.

\section{Rate of approach}\label{rate}
\sub{Size of the splitting}
The equation fixing the gap selects the distance between the fragments. To determine this distance to leading order, it suffices to find the exponential decay rate of the splitting. Write \(\gamma_*=3/a_*\). For every \(0<\beta<\gamma_*<\gamma\), along the tuned roots,
\begin{equation}\label{decay}
 c_\gamma D^{-3}e^{-\gamma D}\le \kappa\le C_\beta e^{-\beta D}.
\end{equation}
For the upper bound, let \(d(x)\) be the distance to the nearer of \(0,De_1\). Following the exponential weight method of Agmon,\cite{Agmon} test the ground-state equation with \(e^{2f}\phi\), where \(f=\beta\min(d,n)\). The resulting identity is
\[
 0=\frac a2\|\nabla(e^f\phi)\|_2^2+
 \int\left(-V_A-V_B(\cdot-De_1)+\lambda V_\phi-\mu
                 -\frac a2|\nabla f|^2\right)e^{2f}\phi^2.
\]
The coefficient in parentheses is uniformly positive outside \(d\le R_0'\) for a sufficiently large fixed \(R_0'\), since \(\mu\to-9/(2a_*)\). Inside that set the negative contribution is uniformly bounded by Hardy's inequality. Letting \(n\to\infty\) gives \(\int e^{2\beta d}\phi^2\le C_\beta\). Use a cutoff switching across a strip of fixed width about \(x\cdot e_1=D/2\) in the ground-state test of Eq.~\eqref{var}. Its variance tends to \(R\), and its gradient is supported where \(d\ge D/2-O(1)\). This gives the upper bound.

For the lower bound let \(C_H\ge\sup\|V_\phi\|_\infty\), put \(L_0=-\mu+\lambda C_H\) and use
\[
 (aT+L_0)\phi
 =\bigl(V_A+V_B(\cdot-De_1)+\lambda(C_H-V_\phi)\bigr)\phi.
\]
The source is nonnegative and has a uniformly positive integral on a fixed ball about each fragment center, by the profile convergence. The positive free resolvent kernel and \(\sqrt{2L_0/a}\to\gamma_*\) give
\[
 \phi(x)\ge c_\gamma D^{-1}e^{-\gamma D/2}
\]
on a cylinder of fixed cross-section joining the centers. Indeed every point lies within \(D/2+O(1)\) of all points in at least one source ball. On the two unit-length end slabs the same argument gives a uniform positive lower bound. The averages of \(t=\chi/\phi\) on those slabs tend to \(-\sqrt{q/p}\) and \(\sqrt{p/q}\), respectively, by the \(L^2\) profile convergence and the local lower bounds for \(\phi\). Averaging along the cylinder and applying Cauchy--Schwarz gives \(\int_{\rm cyl}|\partial_1t|^2\ge c/D\). The ground-state transform of Eq.~\eqref{transform} gives \(\kappa=(a/2)\int\phi^2|\nabla t|^2\), proving the lower bound.

Since \(\kappa\sim J_*/(cK)\), Eq.~\eqref{decay} gives
\[
 \lim_{K\to\infty}\frac{D}{\log K}=\frac{a_*}{3}.
\]
This argument fixes the coefficient of $\log K$ alone. In particular, a power of $D$ multiplying the exponential in the splitting would contribute a term of order $\log\log K$ to the distance.
The algebraic prefactor in the splitting remains undetermined.

\sub{Interfragment repulsion and orbital relaxation}
To distinguish the direct Coulomb interaction between the fragments from the changes in their self energies we first approximate the individual orbitals at the \emph{current} value of \(a\). Put \(Q_A=3\), \(Q_B=4\), and \(\varepsilon=D^{-2}+\lambda\). Let \(\widetilde u_i\) be the normalized isolated ground orbital at \(a\), cut off in its own frame at radius \(D/4\) and equal to the uncut orbital up to normalization inside radius \(D/5\). With \(j\ne i\),
\[
 m_i=e_i(a)-Q_j/D,\qquad
 \|(k-m_i)\widetilde u_i\|_2=O(\varepsilon),\qquad
 \|(1-P)\widetilde u_i\|_{H^1}=O(\varepsilon).
\]
The isolated orbitals have uniformly exponentially small \(H^1\) tails by the same weighted identity, applied to their uniformly negative energies. On the cutoff support the opposite potential differs from \(Q_j/D\) by at most \(C(1+|x-X_i|)/D^2\), where \(X_i\) is the fragment center. The exponential moment controls this residual, and the Hartree residual is \(O(\lambda)\). The gap above \(P\), followed by form coercivity, gives the second estimate. Projecting the residual onto \(P\) gives \(|m_i-\mu|=O(\kappa+\varepsilon)\). Consequently,
\[
 e_A(a)-e_B(a)=D^{-1}+O(\varepsilon),\qquad
 a-a_*=\frac{1}{(t_A-t_B)D}+O(\varepsilon).
\]
For the second expansion, the fragment operators have common domain $H^2$ by Hardy's inequality and depend analytically on $a$. The resolvent on a small contour about either simple ground level is analytic into $H^2$ by the Neumann series. Thus the levels and normalized positive orbitals admit Taylor expansions there. Applying the first-order expansion with quadratic remainder to the difference of levels gives the stated error, since the slope $t_A-t_B$ is nonzero.

To identify the rotation within the low subspace, let $v_i=P\widetilde u_i$. The preceding estimates give $\|v_i-\widetilde u_i\|_{H^1}=O(\varepsilon)$. The cutoff orbitals are orthonormal, so the Gram matrix of the $v_i$ is $I+O(\varepsilon)$. Multiplication by its inverse square root gives an orthonormal basis $\widehat u_A,\widehat u_B$ of $\operatorname{ran}P$ with $\|\widehat u_i-\widetilde u_i\|_{H^1}=O(\varepsilon)$. In this basis the matrix of $\eta$ is $\operatorname{diag}(1,0)+O(\varepsilon)$, since the cutoff supports lie where $\eta=1$ and $\eta=0$, respectively.

Write $\phi=b_A\widehat u_A+b_B\widehat u_B$. The exact population equation gives $b_A^2=p+O(\varepsilon)$, and normalization gives $b_B^2=q+O(\varepsilon)$. Both overlaps with the nonnegative cutoff orbitals are positive. Since $p,q$ are fixed and positive, $(b_A,b_B)=(\sqrt p,\sqrt q)+O(\varepsilon)$. Orthogonality and the positive pair overlap fix $\chi=-b_B\widehat u_A+b_A\widehat u_B$. Substitution in the definitions of $\ell_A,\ell_B$ yields $\|\ell_i-\widetilde u_i\|_{H^1}=O(\varepsilon)$.

With $\nu_\eta=\operatorname{Var}_{\phi^2}(\eta)$, set
\[
 J_D=\mathcal D(\ell_A^2-\ell_B^2,\ell_A^2-\ell_B^2),\qquad
 c_D=\frac{\lambda J_D}{\kappa}
     =c\,\frac{\nu_\eta}{R}\frac{J_D}{\widehat J}.
\]
Then
\[
 \begin{aligned}
 J_D&=J_{u_A(a)}+J_{u_B(a)}-\frac2D+O(\varepsilon),\\
 \bigl\|(P\otimes P)W_\phi(P\otimes P)-J_D L\otimes L\bigr\|
   &=O(\varepsilon).
 \end{aligned}
\]
For the first line, the cross integral of the cutoff densities is \(D^{-1}+O(D^{-2})\) by the kernel difference bound and their bounded first moments. Hardy's inequality controls replacement of the cutoff profiles. For the second line, every term besides the density-difference pairing contains \(\ell_A\ell_B\), which is small in the Coulomb pairings by the same replacement. Also \(\nu_\eta=R+O(e^{-bD})\) for some \(b>0\), by the weighted estimate on the transition strip of the population weight. Consequently $c_D-c=O(\varepsilon)$. For comparison the transition integral obeys $J=RJ_D+O(\varepsilon)$ by expanding $\phi\chi=\sqrt R(\ell_B^2-\ell_A^2)+(p-q)\ell_A\ell_B$. Thus $d/R$ and $c_D$ agree to this accuracy, but generally differ at finite $D$.

If $\widehat J$ in the gap equation is replaced throughout by $J_*$, the root argument applies with lower bound $J_*$ and the preceding profile estimates still hold. Write $S(a)=15/(8a)+J_{u_B(a)}$. This function is analytic locally by the orbital expansion and continuity of the Coulomb four-linear form on $H^1$. Taylor expansion gives, for this constant choice alone,
\[
 \frac{c_D}{c}=\frac{\nu_\eta J_D}{R J_*}
 =1-\frac{C_1}{D}+O(\varepsilon),\qquad
 C_1=\frac{2-S'(a_*)/(t_A-t_B)}{J_*}.
\]
For Eq.~\eqref{tuning}, both terms in the numerator of $C_1$ have already been included in $\widehat J$. In the quadruple-zeta calculation $C_1\simeq8.47$ (Table~S6).

\sub{Error in the energy fractions}
Write \(\mathbb P\) for the two-electron projection of Appendix~\ref{exact}, \(\xi=(1-\mathbb P)\Xi\), and \(C_H\) for a uniform bound on \(V_\phi\). For the low-energy states in that appendix,
\[
 \bigl|\langle W_\phi\mathbb P\Xi,\xi\rangle\bigr|
 \le \|W_\phi\mathbb P\Xi\|_2\|\xi\|_2
 =O(\sqrt\lambda),\qquad
 W_\phi[\xi]\ge-2C_H\|\xi\|_2^2.
\]
Hardy's inequality bounds the first factor uniformly. In particular, $(E-F)/b_K$ differs from the lowest eigenvalue of \(\K(c_D)\) by \(O(\rho_K)\), where \(\rho_K=\varepsilon+\sqrt\lambda\). The lower bound drops \(S[\xi]\), and the upper bound lifts a lowest eigenvector of the compression.

For the constrained energies the corresponding estimates are

\[
 \frac{E_j-F}{b_K}=e_j(c_D)+O(\rho_K),
 \qquad j=\mathrm{pop},m ,
\]
where \(e_j(c_D)\) denotes the same scalar minimum with \(c\) replaced by \(c_D\).

\head{Lower bound.} For each constraint choose nonnegative symmetric states whose energies, in the primed units of Sec.~\ref{family}, lie within \(O(\kappa\rho_K)\) of the infimum. The coefficient matrices \(\mathsf{M}_K\) in the two-orbital space converge to the unique nonnegative minimizing matrix. Indeed, the compactness argument in Appendix~\ref{app:cost} gives a further subsequence attaining the same minimum from every subsequence. This gives a uniform positive lower bound on the diagonal entries for large $K$ without assuming a rate for their convergence. The squared row norms are \(p,q\) up to \(O(\rho_K)\), by the population constraint, the \(L^2\) projection error and \(P\eta P=\operatorname{diag}(1,0)+O(\varepsilon)\) on the scalar low space. Set \(u=(\mathsf{M}_K)_{AB}^2\) and adjust the two diagonal entries to \(\sqrt{p-u},\sqrt{q-u}\). This changes the matrix by \(O(\rho_K)\), since both limiting diagonal entries are positive. The compressed population cost changes by \(O(\rho_K)\). For the density bound, the corresponding step kernel approximates \(f\) in weighted \(L^2\) to \(O(\rho_K)\), by the same product-basis argument following \eqref{angle}, now with \(1_{I_i}\phi=\sqrt{p_i}\widetilde u_i+O_{L^2}(\varepsilon)\). Restricted row norms and the angle on the quadrant arc are Lipschitz in the required norms. The variance in \eqref{angle} is therefore \(R\theta(u)^2+O(\rho_K)\).

\head{Upper bound.} Use the scalar minimizers at \(c_D\). They remain in a compact subinterval of \((R,q)\) by continuity and uniqueness at \(c\). The population basis rotation and marginal adjustment are \(O(\varepsilon)\). For density recovery, \(\|w-1_{I_B}\|_{L^2(d\nu)}=O(\varepsilon)\) by \(w\phi=\sqrt q\,\ell_B\). The trigonometric map and the matrix map defining \(\mathsf{Y}\) are Lipschitz on the relevant neighborhoods, with the eigenvalues of \(\mathsf B\) uniformly separated from zero and each other. Thus the trial has the desired product coefficients to \(O(\varepsilon)\), and \eqref{saturate} is exact. The interaction estimate then gives the stated recovery error.

Since the model minima are locally Lipschitz in the coupling and \(s(c)>0\), the fractions $\Lambda_{j,K}=(E_j-E)/(F-E)$ satisfy
\[
 \Lambda_{j,K}=1+\frac{e_j(c_D)}{s(c_D)}+O(\rho_K)
        =\Lambda_j+O((\log K)^{-2}).
\]
Here both $\rho_K$ and $|c_D-c|$ are $O((\log K)^{-2})$ for Eq.~\eqref{tuning}.

\sub{The kinetic ratio}\label{kinrate}
Let $A_D$ denote the compression of $(H-F')/\kappa$ to the low subspace of Appendix~\ref{exact}. In its moving basis,
$A_D=\K(c)+O(\varepsilon)$ by the interaction estimate above and $c_D=c+O(\varepsilon)$. Let $y$ be the low coordinates of a normalized ground vector $\Xi$ and $e_K=(E'-F')/\kappa$. The projected eigenvalue equation gives
\[
  \|(A_D-e_K)y\|\le C(\lambda/\kappa)\|\xi\|_2=O(\sqrt\lambda).
\]
Indeed $S$ has no off-diagonal block, and Hardy's inequality bounds $\|W_\phi v\|_2$ uniformly on the unit sphere of the low subspace. The eigenvalue $e_K$ tends to the simple lowest eigenvalue of $\K(c)$. On its orthogonal complement the inverse of $\K(c)-e_K$ is therefore uniformly bounded. Since $\|y\|^2=1-O(\lambda)$, up to phase $y$ differs from the normalized model ground vector by $O(\varepsilon+\sqrt\lambda)$.

Write $t_i(a)$ for the isolated kinetic expectations, so $t_i=t_i(a_*)$. The disjoint cutoff profiles approximate $\ell_i$ in $H^1$ to $O(\varepsilon)$, and cutting off changes $t_i(a)$ by exponentially little. Thus the kinetic matrix in the localized basis is diagonal with entries $t_A(a),t_B(a)$ up to $O(\varepsilon)$. The high component contributes $O(\sqrt\lambda)$ including the cross terms (Appendix~\ref{exact}). Dividing by the HF expectation, which stays positive in these units, gives
\[
 \frac{-\excess}{T_{\HF}}=f(a)+O(D^{-2}),\qquad
 f(a)=\frac{\Delta(c)[t_A(a)-t_B(a)]}{2[pt_A(a)+qt_B(a)]}.
\]
Here $\Delta(c)$ denotes the transfer at fixed $p$ in the limiting model. Taylor expansion at the isolated crossing yields
\[
 \frac{-\excess}{T_{\HF}}=f(a_*)+
 \frac{f'(a_*)}{(t_A-t_B)D}+O(D^{-2}).
\]
The expansion alone gives no lower bound on the magnitude of the coefficient. In Table~\ref{series} we use $\Delta(c_D)$ in place of $\Delta(c)$, a change of order $D^{-2}$ by simplicity of the model ground state.

\section{Computational details}\label{comp}
\sub{Finite orbital calculations}
We used PySCF for the one- and two-electron integrals and for the RHF orbitals of the molecular calculations,\cite{Py} and NumPy and SciPy for the pair matrices, local potentials, and real-space calculations. The supplementary material gives the pair normalizations, quadrature grids, potential exponents, solver tolerances, and raw energies. The projected tests of Sec.~\ref{ratemain} and Table~S5 use the entire space of pair excitations. Equation~\eqref{test}, by contrast, bounds the complement of the first two orbitals analytically.

For clarity we give the reason for the finite test. Let $B_{ab}=\lambda(0a|0b)$ in real spatial orbitals, where $0$ denotes $\phi$ and $a,b$ are virtual. On the singlet space orthogonal to the reference and on the triplet space, subtract $F$ and the matrix $B$ on singly excited configurations, leaving the double-excitation block and its coupling to singles otherwise unchanged. Positivity of both matrices suffices. Indeed write a normalized determinant in the reference, single, and double sectors as $(z_0,X,Y)$, using spin-orbital coefficients. The reference has no coupling to singles. The determinant identity
\[
 z_0 Y_{a\uparrow,b\downarrow}
 =X_{a\uparrow,1}X_{b\downarrow,2}
  -X_{a\uparrow,2}X_{b\downarrow,1}
\]
uses the two occupied columns $1,2$ and consistently oriented minors. When $z_0\ne0$, choose its phase real. The magnitude of twice the reference--double cross term is at most $\sum_{\sigma,i}\langle X_{\sigma,i},B X_{\sigma,i}\rangle$ by Cauchy--Schwarz for $B\ge0$ and $2xy\le x^2+y^2$. For $z_0=0$ the cross term vanishes. The bound is invariant under the unitary change from spin-orbital singles to singlet and triplet singles. These statements use a common energy unit in each calculation.

\sub{AI Use Disclosure}
To assist with derivations, programming, and consistency checks, the author used OpenAI Codex (GPT-6.2 Sol and GPT-6.3 Astra) and Anthropic Claude (Fable 5.2 and Opus 5.6). The author reviewed the AI-assisted content and takes full responsibility for the article.

\end{document}


\begin{center}
\large\textbf{Supplementary Material for\\Correlation energy lost by fixing the Hartree--Fock density in a resonant three-center ion}\\[6pt]
\normalsize Myunglae Jo
\end{center}
Equation, table, and figure numbers without the letter S refer to the article.
\section{From the orbital basis to the density constraint}
\subsection{Electronic Hamiltonians and distance selection}

We report electronic energies for two electrons with clamped nuclei, omitting nuclear repulsion. PySCF supplied the Gaussian integrals and self-consistent-field orbitals. We constructed and diagonalized the pair matrices with NumPy and SciPy. For hydrogen we used aug-cc-pV5Z and \(D_{2h}\) symmetry, with RHF energy and gradient tolerances of \(10^{-13}\) and \(10^{-10}\), respectively, and a maximum of 100 cycles.

In real orthonormal RHF orbitals \(\phi_p\), let \(h\) be the one-electron matrix and \(G_{prqs}=(pr|qs)\) the Coulomb integrals in chemists' notation. The symmetric and antisymmetric spatial pair matrices use \(p\le q\) and \(p<q\), respectively. With \(\ell_{pq}=\sqrt{2(1+\delta_{pq})}\), their elements are
\[
 H^\pm_{pq,rs}=\frac{2}{\ell_{pq}\ell_{rs}}
 \bigl[h_{pr}\delta_{qs}+h_{qs}\delta_{pr}+\lambda G_{prqs}
 \pm(h_{ps}\delta_{qr}+h_{qr}\delta_{ps}+\lambda G_{psqr})\bigr].
\]
The molecular calculation retained the totally symmetric singlet block and obtained its lowest eigenpair by dense symmetric diagonalization. The integrals were evaluated without density fitting. Write \(E\) for this FCI eigenvalue and \(F\) for the electronic RHF energy. The target density is \(m=2|\phi_0|^2\). Both \(m\) and the inversion-symmetric ground-state density \(n\) integrate to one on each half of the inversion-related partition.

For the equal-charge series, \(x=K r_{\rm phys}\), the scaled separation is \(R=K R_{\rm phys}\), and the scaled Hamiltonian has unit nuclear charges and \(\lambda=1/K\). Scaled energies and kinetic energies convert to hartree by multiplication by \(K^2\). Define
\[
 k_{ab}=h_{ab}+\lambda(00|ab),\qquad
 B_{ab}=\lambda(0a|0b),\qquad \mu=k_{00}.
\]
The two lowest eigenvalues of \(k_{\rm vv}-\mu I\) are \(\kappa\) and \(\kappa_3\), the energies of the second and third orbitals above the first, with \({\rm v}\) denoting the virtual space. For the normalized lowest virtual eigenvector \(\chi\), \(J=\sum_{ab}\chi_a(0a|0b)\chi_b\) and \(d=\lambda J/\kappa\). For hydrogen \(\lambda=1\). In this supplement $R$ used as a distance denotes the internuclear separation in the computational coordinates. For each \(K\), Brent's method solved \(d(R)-0.4=0\) on \([1.95+0.70\log K,\,2.65+1.6\log K]\) with scaled distance tolerance \(2\times10^{-8}\) bohr. Each evaluation used a one-electron RHF guess, energy and gradient tolerances \(10^{-12}\) and \(3\times10^{-9}\), and at most 110 cycles. The two-level prediction of Sec.~VII.B is \(1+(\theta^2/2-d\sin\theta)/(\sqrt{1+d^2}-1)\) with \(\theta=d\cos\theta\) on \([0,\pi/2]\).

\subsection{Restricted local-potential optimization}

The dual adds \(u(1)+u(2)\) to the electronic Hamiltonian, starting at \(u=0\). Each potential function is a unit-height radial Gaussian, summed over the two centers at \(zR/2\) and \(-zR/2\) for \(z>0\), with one Gaussian at the origin for \(z=0\). Expansion 0 uses exponents \((.04,.13,.45,1.5,5,18)\) at \(z=1\) and \((.08,.30,1.15,4.5)\) at \(z=0\). Expansion 1 adds \((.02,.08,.25,.8,3,10,36)\) at \(1\), \((.16,.65,2.25)\) at \(0\), \((.25,.8,2.5)\) at \(.55\), and \((.2,.7)\) at \(1.55\). Expansion 2 adds \((.09,.36,1.4,5.6)\) at each of \(.3,.8,1.22,1.85,2.8\). The three expansions contain 10, 25 and 45 functions before response truncation. The symmetrized orbital matrix of each function is centered by subtracting its \(00\) element times the identity. Thus \(\int um=0\) and the dual objective is the lowest perturbed singlet eigenvalue \(e(u)\).

For a normalized pair eigenvector \(c\), the symmetric coefficient matrix has \(C_{pp}=c_{pp}\) and \(C_{pq}=C_{qp}=c_{pq}/\sqrt{2}\) for \(p<q\). The spin-summed density matrix is \(2CC^{\mathsf T}\). For each centered potential matrix \(V_i\), the gradient is \(2\operatorname{tr}(V_iCC^{\mathsf T})\), a density-residual moment. The negative Hessian uses twice the reduced resolvent of the perturbed pair Hamiltonian at \(e(u)\), contracted between the projected potential derivatives of the eigenvector. Its initial eigenmodes above the response cutoff are retained and scaled by the inverse square roots of their eigenvalues. No penalty is added. Newton maximization uses at most 14 iterations, stopping at a retained-coordinate gradient norm below \(10^{-9}\) or backtracking to a step of \(10^{-6}\) or smaller. Backtracking halves the step from unity and requires \(0.01\) times the linearized gain, with a \(2\times10^{-13}\) hartree allowance. For hydrogen we require $\|Ac-ec\|_2\le10^{-9}\max(1,\|A\|_\infty)$ for the normalized eigenvector $c$ of each pair matrix $A$ in hartree, using the largest absolute row sum. Table S1 reports the Euclidean gradient norm in the retained, response-scaled Newton coordinates at the final iteration. The norm in the original potential basis is a separate diagnostic.

\subsection{Marginal scaling, quadrature, and bounds}

Let \(a(x)\) be the row of orbital values and put \(\Psi(x,y)=a(x)Ca(y)^{\mathsf T}\). The rescaled amplitude is \(\sqrt{b(x)b(y)}\,\Psi(x,y)\). With \(S_b=\int b\,a^{\mathsf T}a\), start at \(S=I\) and set \(D=CSC^{\mathsf T}\), \(b=(m/2)/\max(aDa^{\mathsf T},10^{-150})\). Stop when the quadrature integral of \(\left|2b\,aCS_bC^{\mathsf T}a^{\mathsf T}-m\right|\) is below \(10^{-12}\), or after 120 iterations. The next iterate uses \(S_b\) divided by \(\sqrt{\max(\operatorname{tr}(CS_bCS_b),10^{-16})}\).

For \(a_0=R/2\), product Gauss--Legendre quadrature uses \(s\in(0,1)\), \(\nu\in(-1,1)\), and \(\xi=1+s/[a_0(1-s)]\). The azimuthally integrated Jacobian in \((\xi,\nu)\) is \(2\pi a_0^3(\xi^2-\nu^2)\). Nodes with \(a_0\xi\ge55\) bohr are discarded. Overlap updates use an azimuthal Fourier representation sampled at \(2L+1\) equally spaced angles for maximum orbital angular momentum \(L\). All hydrogen data in Fig.~4(b) use orders $(110,74)$ in $(s,\nu)$. For equal charges we used $(136,102)$ at $K=1,2,4,8$ and both $(90,62)$ and $(125,92)$ at $K=16,32$, retaining the latter for Tables S2 and S3.

The rescaled estimate uses the target external energy and target marginal kinetic energy. To the latter it adds the quadrature integral of the conditional kinetic term
\[
 b\sum_j\left[
 (\partial_j a)D(\partial_j a)^{\mathsf T}
 -\frac{\bigl((\partial_j a)Da^{\mathsf T}\bigr)^2}
 {\max(aDa^{\mathsf T},10^{-150})}\right]
\]
from the final scaling iteration. For the repulsion, \(W_0\) is the integral-matrix expectation in the unscaled state and \(W_1(x)=\lambda\int|\Psi(x,y)|^2/|x-y|\,dy\) uses analytic Gaussian Coulomb integrals in \(y\). The estimate is \(W_0+2\int(b-1)W_1\). The integral \(\int(b-1)^2W_1\), which we also evaluated, bounds the magnitude of the omitted quadratic term for exact integration.

In exact arithmetic the dual satisfies \(e(u)\le E_m^{\rm basis}\le F\), where \(E_m^{\rm basis}\) is the minimum of the density-constrained singlet search in the same orbital space. At $u=0$ the dual value is $E$. A continuum upper bound would require a normalized trial state of finite kinetic energy with exact density \(m\) and a bound on its energy. The grid matching and approximate energy evaluation do not supply that bound, and the dual inequality applies only in the chosen basis. Figures~4(b) and S1 show \(100(E_m^{\rm est}-E)/(F-E)\), where \(E_m^{\rm est}\) is the dual or the rescaled value. Figure~4(b) retains the hydrogen points for which the global spinor test succeeded. Both figures use expansion 1 and response cutoff $10^{-6}$.

\subsection{Sensitivity of the hydrogen estimates}
For expansion 1 in aug-cc-pV5Z, the dual and rescaled losses are $0.5599\%$ and $0.5593\%$ at $1.40$ bohr and $3.8452\%$ and $3.8450\%$ at $2.25$ bohr. The integrated absolute density residuals on the grid after rescaling are $4.56\times10^{-13}$ and $2.01\times10^{-13}$ electrons, respectively. Quadrature gives $2.72\times10^{-8}$ and $2.24\times10^{-8}$ hartree for the integral bounding the omitted quadratic term. These diagnostics concern the rescaling at fixed basis and grid.

With expansion 2 in aug-cc-pV5Z, the dual and rescaled estimates of the loss are $(0.5601\%,0.5593\%)$ at $1.40$ bohr and $(3.8456\%,3.8451\%)$ at $2.25$ bohr. With expansion 1 in aug-cc-pVQZ the corresponding pairs are $(0.5632\%,0.5638\%)$ and $(3.8887\%,3.8797\%)$. Changing the orbital basis shifts the estimates more than the difference between the two methods in the larger basis. The shifts measure sensitivity to the basis, with no bound on the remaining error.

\subsection{Equal nuclear charges}
In $\mathrm H_2$ the energy difference $\kappa_3$ between the first and third Hartree levels is comparable to $\kappa$. To increase $\kappa_3/\kappa$ we replaced both protons by nuclei of charge $K$ and adjusted their separation to keep $d=0.4$, for which the two-level prediction is $1.0814\%$. As $\kappa_3/\kappa$ grows from $1.40$ to $6.45$ in Fig.~S1, the dual estimate rises slightly before falling to $3.14\%$. At the two higher charges the dual and rescaled estimates separate appreciably (Tables~S2 and S3). At $K=32$, for example, the dual and rescaled values change from $1.93\%$ and $1.55\%$ to $2.12\%$ and $1.71\%$ when we enlarge the expansion. Figure~S1 therefore shows the first four charges only. They do not reach the two-level regime.

\begin{center}
\includegraphics[width=.55\linewidth]{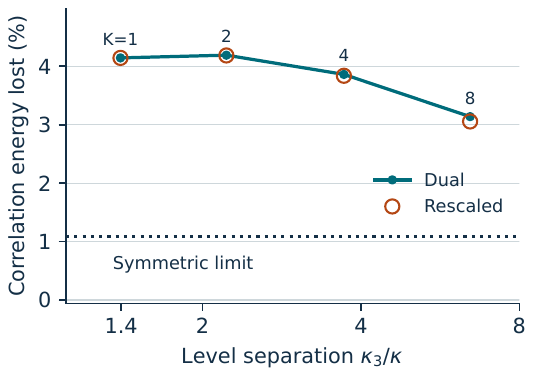}
\end{center}
\noindent\textbf{Figure S1.} Estimated density loss for two equal charges $K$ (labels) at $d=0.4$ in the scaled aug-cc-pV5Z basis. Filled and open circles denote the dual and rescaled estimates. The dotted line gives the two-level prediction. The closed-shell global test was inconclusive at $K=1$. The abscissa is logarithmic.
{\par\footnotesize\textit{Alt text.} The dual estimate rises slightly from 4.14 percent at charge 1 to 4.19 percent at charge 2. At charge 8 the dual and rescaled estimates are 3.14 and 3.06 percent, still well above the two-level prediction of 1.08 percent.\par}

\section{Stability and three-center calculations}

The local real spin-breaking curvature is tested by the lowest eigenvalue of \(k_{\rm vv}-\mu I-2B_{\rm vv}\). The sufficient global spinor test instead removes the closed-shell pair from the singlet, shifts both spatial pair matrices by subtracting \((F+\epsilon_{\rm shift})I\), and subtracts \(B_{\rm vv}\) on single excitations \((0,a)\) in each sector. Both projected matrices must admit Cholesky factorizations. The hydrogen test operates by spatial symmetry blocks with \(\epsilon_{\rm shift}=10^{-6}\) hartree. The three-center test uses full sectors with \(\epsilon_{\rm shift}=10^{-5}\) hartree. Positive definiteness in exact arithmetic suffices for finite-space global spinor minimality. A failed factorization alone is inconclusive.

For the instability line of Fig.~4(b) we located the first change of sign of the lowest spin-breaking curvature of the hydrogen molecule near $2.30$ bohr. The resulting $2.29899$ bohr belongs to the aug-cc-pV5Z basis.

\subsection{Fixed geometry at isolated-fragment resonance}
To isolate the kinetic effect we fixed the isolated-fragment resonance and varied $K$ with all distances proportional to $1/K$. In coordinates $y=K r_{\rm phys}$ the positions are \(0\) for charge \(3K\) and \((2,0,\pm4/8.3641343755)\) for charges \(2K\), where $8.3641343755$ is the midpoint of the enclosure of $a_*$ in Sec.~\ref{enclosures}. At $K=4$ the outer nuclei are at $(0.5,0,\pm0.11956)$ bohr. This geometry does not impose the two conditions in Eq.~(\Atuning), so it tests the sign of the kinetic change on a different sequence from those in Table~I. For \(K=1,2,4\), the uncontracted He cc-pVTZ and cc-pVQZ primitives are scaled in exponent by \((Z/2)^2\) at each nucleus of charge \(Z\), yielding the spaces T and Q with 51 and 99 orbitals. The singlet Rayleigh--Ritz solver preconditions the residual diagonally with a denominator floor of $0.05$ hartree. It stops when the residual norm falls below $10^{-10}$ hartree or after 90 iterations. We accept a run only if its final residual norm is below $10^{-8}$ hartree. Separately, Cholesky factorization tests positivity of $H^+-(E_{\rm Ritz}-10^{-8}\,\mathrm{hartree})I$. If the factorization succeeds, the lowest eigenvalue lies within $10^{-8}$ hartree of the Ritz value, apart from rounding errors.

UHF starts use opposite rotations of \(0\), \(30\), and \(60\) degrees into the first RHF virtual orbital. The lowest converged UHF energy selects the unrestricted reference. Kinetic energies in hartree are contractions of the bare kinetic matrix with the corresponding spin-summed density matrices. The reported difference is \(100(T_{\rm CI}-T_{\rm ref})/T_{\rm ref}\). Both bases show negative curvature and a lower UHF stationary energy at \(K=1,2\). We report the lowest stationary energy found in these runs, whose global optimality is unknown. At \(K=4\) all starts recover the closed-shell energy and both projected tests pass in each basis. The HF kinetic excess is about $1\%$ in both bases at this geometry (Table~S5).

Dilating the entire nuclear frame gives a second estimate of the kinetic energy from the energy derivative, through the relation $T=-E-\partial_\gamma E$ used for Eq.~(\Aforce). At $K=4$ the Q-basis kinetic difference relative to RHF changes from $-0.991\%$ to $-0.992\%$ when inferred from the energy derivatives. In the T basis it changes from $-1.004\%$ to $-0.992\%$. The dilation identity need not hold exactly in a finite orbital space.

\subsection{Geometry at fixed mean population and splitting}
To impose the two conditions on the three-center ion, we worked in $y=K r_{\rm phys}$, with origin at the midpoint of the nuclear pair. The three positions are $(-D/a,0,0)$ and $(0,0,\pm4/a)$. The exponents in $y$ are those of the uncontracted He sets multiplied by $(3/2)^2$ at the atom and left unchanged on the pair. In these units the repulsion has coefficient $1/K$. Division of the one-electron gap by $a$ gives $\kappa$ in the units of Eq.~(\Ascale). Likewise we divided the Coulomb integral of the isolated pair orbital computed at $a$ by $a$. Only the comparison with the constant $J_*$ in Table~S6 uses this integral at $a_*$.

The isolated pair integral in $\widehat J$ is evaluated in the working orbital basis at the current $a$. The lowest orbital of the core Hamiltonian initializes the Hartree iteration. In the atomic basis we mix 35\% of the new rank-one projector into the previous density matrix, targeting a Frobenius residual below $3\times10^{-11}$. On the PySCF atom-centered grid the weight is $\eta=\min(1,\max(0,-1-3ay_1/D))$. For Table S6 the Powell hybrid root solver started from $(a,D)=(9.57,27.85)$. The programs described in the Data Availability statement of the article list the other starting points. We used a tolerance of $5\times10^{-10}$ in the iteration, monitoring the population residual and the relative splitting residual separately. In each evaluation we recomputed the orbitals and the quadrature. The quadrature error in the normalization (Table~S6) is larger than these residuals. At the roots of Table~S6 we diagonalized the full singlet matrix, evaluated the population with the same quadrature and applied the projected tests with a physical shift of $10^{-5}$ hartree.

\section{One-dimensional constrained searches}
Take $A_i=1_{x_i<0}$ on $n=2\,\mathrm{round}[(b+6)/h]$ points centered about zero, spaced by $h$, with zero exterior values. The prescribed Hartree matrix has off-diagonal $-1/(2h^2)$ and diagonal
\[
 h^{-2}-\operatorname{sech}^2(x_i-b)-\operatorname{sech}^2(x_i+b)+vA_i .
\]
For its normalized positive ground vector $f$ adjust $v$ by scalar root finding to give $\sum_i A_i m_i=p$, where $m_i=f_i^2$ is a one-electron probability. With $W_{ij}=(1+|x_i-x_j|^2)^{-1/2}$, let $J=(f\chi)^TW(f\chi)$ for the first excited vector $\chi$ (pointwise product), and put $\lambda=0.4\kappa/J$. The corresponding external field contains the subtraction $-\lambda Wm$. Relative to the product energy $F$, the Hamiltonian is
\[
 H_0=(k-\mu)_1+(k-\mu)_2+
 \lambda\operatorname{diag}\{W_{ij}-(Wm)_i-(Wm)_j+m^TWm\}.
\]
We diagonalize by sparse shift-invert iteration below the spectrum. For the mean constraint we add $z\kappa(A_i+A_j-2p)$ on the diagonal and choose $z\in[-1,1]$ so that the expectation of $A_i+A_j-2p$ vanishes. The two meshes use the same well separations, with $v$ and $\lambda$ determined on each mesh.

For the density, a symmetric matrix $Y$ and real multipliers $d_i$ solve
\[
 [H_0+\operatorname{diag}(d_i+d_j)]Y=0,\qquad
 \sum_j Y_{ij}^2=m_i .
\]
Here the first equation uses vectorized $Y$. The additive constant of the potential absorbs the eigenvalue. Newton iteration from the population solution uses the bordered matrix with the shifted Hamiltonian in the upper left, $B_{ij,l}=Y_{ij}(\delta_{il}+\delta_{jl})$ in the upper right, $B^T$ in the lower left, and zero in the lower right. We symmetrize the amplitude after each update. The positive solution is the lowest eigenvector for its local multipliers by irreducibility and negative nearest-neighbor hopping. We checked the smallest eigenvalue by a separate sparse solve. Subtracting $2m^Td$ gives the dual energy in the same convention as $Y^TH_0Y$. The two values agreed within $10^{-7}$ of the unconstrained correlation magnitude. These checks are numerical. The continuum theorem does not assume that either mesh has reached its limiting value.

\clearpage
\begingroup\small\setlength{\parskip}{1pt}\setlength{\topsep}{2pt}
\section{Numerical values}
Energies in the following tables are electronic energies in physical hartree unless specified otherwise. Percentages use the unrounded values. The machine-readable results described in the Data Availability statement of the article contain additional digits and residuals.
\tabhead{S1. Estimated density loss of the hydrogen molecule, Fig.~4(b)}{\noindent\footnotesize\textit{Alt text.} The energy penalty of fixing the molecular hydrogen density increases on stretching. Dual and rescaled estimates agree closely at 1.40 and 2.25 bohr.\par}\begin{center}\small\setlength{\tabcolsep}{3.5pt}\begin{tabular}{rrrrrrrrr}\toprule $R$ & $F$ & $E$ & $E_m^{\rm dual}$ & Dual (\%) & Rescaled (\%) & $\|g\|$ & $d$ & $\kappa_3/\kappa$\\\midrule
0.90 & -2.15541611 & -2.19444187 & -2.19440640 & 0.0909 & 0.0914 & 3.6e-15 & 0.0342 & 1.001\\
1.15 & -1.98839824 & -2.02790348 & -2.02780820 & 0.2412 & 0.2414 & 3.1e-15 & 0.0704 & 1.028\\
1.40 & -1.84789637 & -1.88853754 & -1.88830998 & 0.5599 & 0.5593 & 9.4e-13 & 0.1137 & 1.071\\
1.60 & -1.75133185 & -1.79338111 & -1.79296763 & 0.9833 & 0.9827 & 1.9e-11 & 0.1606 & 1.119\\
1.80 & -1.66649977 & -1.71043761 & -1.70973535 & 1.5983 & 1.5977 & 1.9e-10 & 0.2179 & 1.180\\
1.95 & -1.60948426 & -1.65518019 & -1.65417191 & 2.2065 & 2.2059 & 1.8e-15 & 0.2671 & 1.235\\
2.10 & -1.55741516 & -1.60518492 & -1.60377414 & 2.9533 & 2.9529 & 4.2e-14 & 0.3215 & 1.299\\
2.25 & -1.50974164 & -1.55992201 & -1.55799246 & 3.8452 & 3.8450 & 1.4e-12 & 0.3810 & 1.372\\
\bottomrule\end{tabular}\end{center}
Here $E_m^{\rm dual}$ is the maximized dual value and $\|g\|$ the final retained-coordinate norm. The rescaled energy follows by adding the indicated fraction of $F-E$ to $E$. Distances are in bohr. At $0.90$ bohr the second Hartree level has gerade symmetry, and the two-level formula does not apply.
\tabhead{S2. Estimated density loss for equal charges ($K=1,2,4,8$ shown in Fig.~S1)}{\noindent\footnotesize\textit{Alt text.} For equal charges the exchange-to-gap ratio is held at 0.4. The third-level separation in gap units grows from 1.40 to 20.10. At charge 32 the dual estimate is 1.93 percent and the rescaled estimate is 1.55 percent.\par}\begin{center}\footnotesize\setlength{\tabcolsep}{3pt}\begin{tabular}{rrrrrrrrrr}\toprule $K$ & $R_{\rm phys}$ & $\kappa_3/\kappa$ & $\kappa_y$ & $J_y$ & $d$ & $F$ & $E$ & Dual (\%) & Rescaled (\%)\\\midrule
1 & 2.295305 & 1.396 & 0.26335 & 0.10534 & 0.400 & -1.4961334 & -1.5471112 & 4.1433 & 4.1431\\
2 & 1.494303 & 2.219 & 0.19206 & 0.15364 & 0.400 & -6.2648492 & -6.3496231 & 4.1900 & 4.1848\\
4 & 0.955706 & 3.712 & 0.11181 & 0.17890 & 0.400 & -24.1577781 & -24.3189337 & 3.8608 & 3.8374\\
8 & 0.581546 & 6.448 & 0.06175 & 0.19759 & 0.400 & -92.0635806 & -92.3914331 & 3.1380 & 3.0555\\
16 & 0.341051 & 11.549 & 0.03334 & 0.21338 & 0.400 & -352.5101022 & -353.1930033 & 2.4363 & 2.2736\\
32 & 0.195076 & 20.097 & 0.01770 & 0.22655 & 0.400 & -1360.0961175 & -1361.5208183 & 1.9317 & 1.5479\\
\bottomrule\end{tabular}\end{center}
The $K=16,32$ rows are omitted from Fig.~S1. Here $y=K r_{\rm phys}$, $\kappa_y$ is the gap in units of $K^2$ hartree and $J_y$ is the bare transition Coulomb integral in $y$. Thus $d=J_y/(K\kappa_y)$. The physical gap and integral are $K^2\kappa_y$ and $KJ_y$, respectively.
\tabhead{S3. Sensitivity to the potential expansion}{\noindent\footnotesize\textit{Alt text.} A larger potential basis raises the two estimates at charge 32 to 2.12 and 1.71 percent. Small optimizer residuals do not establish basis convergence.\par}\begin{center}\small\begin{tabular}{rrrrrrr}\toprule $K$ & Rank 1 & Rank 2 & Dual 2 (\%) & Rescaled 2 (\%) & $\|g_1\|$ & $\|g_2\|$\\\midrule
1 & 15 & 20 & 4.1439 & 4.1434 & 5.1e-07 & 9.4e-07\\
2 & 16 & 20 & 4.1898 & 4.1847 & 4.5e-07 & 1.1e-06\\
4 & 15 & 20 & 3.8633 & 3.8424 & 4.1e-07 & 8.7e-07\\
8 & 15 & 21 & 3.1405 & 3.0691 & 4.7e-07 & 2.7e-06\\
16 & 15 & 20 & 2.4633 & 2.2693 & 9.7e-07 & 3.1e-06\\
32 & 15 & 20 & 2.1180 & 1.7129 & 8.5e-07 & 2.2e-06\\
\bottomrule\end{tabular}\end{center}
Labels 1 and 2 denote the 25- and 45-function expansions at the same cutoff. Rank counts the retained directions. The retained directions of the two expansions need not be nested, so the larger expansion can give a slightly smaller dual value, as at $K=2$. The optimality condition is imposed on the retained, response-scaled coordinates. The gradients above are in the original coordinates. At $K=32$, changing grid order from $(90,62)$ to $(125,92)$ changes the expansion-1 rescaled fraction from $1.5442\%$ to $1.5479\%$, much less than changing the potential expansion.
\endgroup
\clearpage
\begingroup\small\setlength{\parskip}{1pt}\setlength{\topsep}{2pt}
\tabhead{S4. Double wells, Fig.~4(c,d)}{\noindent\footnotesize\textit{Alt text.} Two mesh spacings give distinct density and population losses in the asymmetric well. In the symmetric well at the largest separation the two density estimates straddle the limiting value of 1.0814 percent.\par}\begin{center}\small\begin{tabular}{rrrrrrrr}\toprule $p$ & $b$ & $h$ & $\kappa_3/\kappa$ & $(F-E)/\kappa$ & Pop. (\%) & Density (\%) & Residual\\\midrule
0.50 & 2.5 & 0.250 & 20.24 & 0.077355 & 0.00000 & 1.57511 & 2.1e-17\\
0.50 & 3.5 & 0.250 & 143.62 & 0.077083 & 0.00000 & 1.17133 & 1.4e-17\\
0.50 & 4.5 & 0.250 & 1046.05 & 0.077040 & 0.00000 & 1.09164 & 1.4e-17\\
0.50 & 5.5 & 0.250 & 7658.43 & 0.077034 & 0.00000 & 1.07622 & 1.4e-17\\
0.85 & 2.5 & 0.250 & 14.38 & 0.061709 & 28.15058 & 28.48879 & 1.4e-17\\
0.85 & 3.5 & 0.250 & 102.52 & 0.058448 & 30.18182 & 30.41379 & 1.4e-17\\
0.85 & 4.5 & 0.250 & 747.00 & 0.058175 & 30.33781 & 30.53635 & 1.4e-17\\
0.85 & 5.5 & 0.250 & 5469.19 & 0.058144 & 30.35349 & 30.54551 & 2.8e-17\\
0.50 & 2.5 & 0.125 & 20.20 & 0.077356 & 0.00000 & 1.58418 & 1.4e-17\\
0.50 & 3.5 & 0.125 & 143.50 & 0.077083 & 0.00000 & 1.17808 & 3.5e-18\\
0.50 & 4.5 & 0.125 & 1046.90 & 0.077040 & 0.00000 & 1.09809 & 6.9e-18\\
0.50 & 5.5 & 0.125 & 7677.97 & 0.077034 & 0.00000 & 1.08264 & 3.5e-18\\
0.85 & 2.5 & 0.125 & 14.35 & 0.061731 & 28.13509 & 28.47391 & 6.9e-18\\
0.85 & 3.5 & 0.125 & 102.44 & 0.058448 & 30.18163 & 30.41487 & 6.9e-18\\
0.85 & 4.5 & 0.125 & 747.60 & 0.058175 & 30.33788 & 30.53760 & 6.9e-18\\
0.85 & 5.5 & 0.125 & 5483.14 & 0.058144 & 30.35351 & 30.54669 & 1.4e-17\\
\bottomrule\end{tabular}\end{center}
Residual is the largest absolute error in a one-electron site probability.
\tabhead{S5. Three-center ion with distances proportional to $1/K$}{\noindent\footnotesize\textit{Alt text.} Restricted, unrestricted and configuration-interaction energies accompany kinetic differences. The kinetic difference from the restricted reference changes sign between charge multipliers 1 and 2. At 4 the restricted and unrestricted references coincide, the difference is about minus 1 percent, and the projected tests pass in both bases.\par}\begin{center}\footnotesize\setlength{\tabcolsep}{2.6pt}\begin{tabular}{rrrrrrrrrrl}\toprule $K$ & Basis & $F_{\rm r}$ & $F_{\rm u}$ & $E$ & $T_{\rm r}$ & $T_{\rm CI}$ & Direct & Virial & UHF & Closed shell\\\midrule
1 & T & -11.701944 & -11.973968 & -12.007532 & 5.946480 & 6.632704 & 11.5400 & 11.7316 & -2.544 & Unstable\\
1 & Q & -11.705403 & -11.977023 & -12.010895 & 5.944924 & 6.633810 & 11.5878 & 11.6109 & -2.564 & Unstable\\
2 & T & -49.070837 & -49.164153 & -49.365839 & 26.772997 & 26.586669 & -0.6960 & -0.6064 & -1.281 & Unstable\\
2 & Q & -49.085405 & -49.178441 & -49.381251 & 26.750647 & 26.582551 & -0.6284 & -0.6264 & -1.272 & Unstable\\
4 & T & -201.532674 & -201.532674 & -201.685399 & 118.706221 & 117.514004 & -1.0043 & -0.9917 & -1.004 & Pass\\
4 & Q & -201.586507 & -201.586507 & -201.742101 & 118.550483 & 117.375358 & -0.9912 & -0.9923 & -0.991 & Pass\\
\bottomrule\end{tabular}\end{center}
The column $F_{\rm u}$ gives the lowest UHF energy found from the specified starts. The subscript r denotes RHF even at an instability. The columns Direct and Virial give $100(T_{\rm CI}/T_{\rm r}-1)$ directly and via $T=-E-\partial_\gamma E$, using the energy of each state and a central difference at $1\pm10^{-4}$. Only the nuclear positions and basis centers are dilated. Exponents remain fixed. The column UHF gives the direct kinetic difference relative to the UHF state. Unstable denotes negative spin curvature. Pass denotes numerical positivity of both projected matrices.
\tabhead{S6. Constant $J_*$ comparison at $K=32$}{\noindent\footnotesize\textit{Alt text.} With the limiting self integral at charge multiplier 32, three basis and grid choices put the scaled distance near 27.85 and exchange ratio near 0.277.\par}\begin{center}\small\begin{tabular}{rrrrrrrr}\toprule Basis & Grid & $a$ & $D$ & $d$ & $\Delta$ & $\Delta T$ (\%) & Norm error\\\midrule
T & 2 & 9.571673 & 27.849972 & 0.27779 & 0.072539 & -1.5565 & -2.7e-06\\
T & 4 & 9.571668 & 27.849789 & 0.27776 & 0.072526 & -1.5563 & -2.1e-06\\
Q & 3 & 9.567593 & 27.846344 & 0.27703 & 0.072168 & -1.5425 & +7.4e-08\\
\bottomrule\end{tabular}\end{center}
Grid denotes the PySCF grid level. Norm error is the integrated squared orbital minus one. The kinetic difference is relative to RHF. Both components of the root residual were below $5\times10^{-11}$ for all three runs. Here $J_*=0.3856275142$ (T) or $0.3858652503$ (Q). The targets are $p=17/20$ and $c=160/51$. To estimate $C_1$ we used centered differences of the isolated pair integral at $a_*$ and the analytic atomic derivative. Steps of $0.002$ and $0.001$ give $8.479$ (T) and $8.474$ (Q) to the digits shown, using $a_*^2t_B=2.482971$.

\clearpage
\endgroup
\section{Constrained search at the tuned three-center geometries}\label{tunedsearch}
For Table III, $p=0.85$, $c=160/51$. Tables S7 and S8 use three tuning rules. The first uses Eq.~(\Atuning), the second substitutes $J_*$ for $\widehat J$ in that equation, and the third fixes $d=cR=0.4$ in place of the splitting condition. We tune the geometry separately for each basis and PySCF grid level. All losses are percentages of $F-E$ at the same geometry. The column headed Model uses the chord formula with $c_D$, evaluated from the localized density difference. We checked that integral independently by contraction in the atomic orbital basis.

The constant $J_*$ omits the interfragment repulsion and the change in the isolated orbitals. The effect is visible at a single charge. At $K=32$ in the T basis it gives $d=0.278$ and $c_D=2.184$, well below $c=3.137$. At this $c_D$ the two-site model predicts a transfer of $0.0733$ electrons and a population loss of $20.09\%$. The corresponding FCI results are $0.0725$ and $19.32\%$. Most of the difference between $19.32\%$ and the $30.36\%$ of Table~I thus arises in setting the coupling.

The energies behind the Model column of Table~III are $s(c_D)b_K$ for $F-E$ and the population loss at $c_D$ times this value for $E_{\popc}-E$, with $b_K=aK^2\kappa$. For Eq.~(\Atuning) in the T basis at grid level 2, the calculated $F-E$ exceeds the model by $0.0365$, $0.0359$, $0.0362$, $0.0363$, and $0.0362$ hartree at $K=8,16,32,64,128$. The calculated $E_{\popc}-E$ lies below the model by $0.0026$, $0.0027$, $0.0025$, $0.0024$, and $0.0023$ hartree. In the Q basis the two differences are $0.0352$ and $0.0037$ hartree at $K=32$, and $0.0354$ and $0.0035$ hartree at $K=128$. An excess in $F-E$ that stays constant while $F-E$ grows in proportion to $K$ lowers the loss by an amount proportional to $1/K$.

\tabhead{S7. Geometry, exchange ratio and population loss}{\noindent\footnotesize\textit{Alt text.} At charge multiplier 32, constant, corrected and fixed-exchange tunings give population losses of about 19, 29 and 30 percent. Grid changes in the corrected series are smaller than the changes between orbital bases.\par}
\begin{center}\footnotesize\setlength{\tabcolsep}{3pt}
\begin{tabular}{lccrrrrrrr}\toprule
Tuning & Basis & Grid & $K$ & $a$ & $D$ & $d$ & $c_D$ & Loss (\%) & Model (\%)\\\midrule
Eq.~(\Atuning) & T & 2 & 8 & 9.10783 & 23.05006 & 0.37613 & 2.96988 & 25.2197 & 28.6590\\
Eq.~(\Atuning) & T & 2 & 16 & 9.42587 & 26.24087 & 0.38648 & 3.04193 & 27.6809 & 29.3954\\
Eq.~(\Atuning) & T & 2 & 32 & 9.54069 & 29.00392 & 0.39232 & 3.08219 & 28.9593 & 29.8029\\
Eq.~(\Atuning) & T & 2 & 64 & 9.55506 & 31.49125 & 0.39549 & 3.10447 & 29.6123 & 30.0271\\
Eq.~(\Atuning) & T & 2 & 128 & 9.52416 & 33.79049 & 0.39725 & 3.11702 & 29.9489 & 30.1531\\
Eq.~(\Atuning) & T & 4 & 8 & 9.10781 & 23.04979 & 0.37609 & 2.96965 & 25.2170 & 28.6566\\
Eq.~(\Atuning) & T & 4 & 16 & 9.42588 & 26.24050 & 0.38644 & 3.04160 & 27.6776 & 29.3920\\
Eq.~(\Atuning) & T & 4 & 32 & 9.54069 & 29.00391 & 0.39232 & 3.08219 & 28.9594 & 29.8029\\
Eq.~(\Atuning) & T & 4 & 64 & 9.55506 & 31.49153 & 0.39555 & 3.10480 & 29.6160 & 30.0305\\
Eq.~(\Atuning) & T & 4 & 128 & 9.52416 & 33.79056 & 0.39727 & 3.11710 & 29.9497 & 30.1539\\
Eq.~(\Atuning) & Q & 3 & 32 & 9.53649 & 28.99511 & 0.39113 & 3.07534 & 28.8340 & 29.7337\\
Eq.~(\Atuning) & Q & 3 & 128 & 9.51575 & 33.83441 & 0.39697 & 3.11538 & 29.9191 & 30.1366\\
\midrule
$J_*$ & T & 2 & 32 & 9.57167 & 27.84997 & 0.27779 & 2.18427 & 19.3161 & 20.0935\\
$J_*$ & T & 4 & 32 & 9.57167 & 27.84979 & 0.27776 & 2.18412 & 19.3141 & 20.0918\\
$J_*$ & Q & 3 & 32 & 9.56759 & 27.84634 & 0.27703 & 2.17996 & 19.2171 & 20.0442\\
\midrule
$d=0.4$ & T & 2 & 8 & 9.10998 & 23.27005 & 0.40000 & 3.15722 & 27.0829 & 30.5547\\
$d=0.4$ & T & 2 & 16 & 9.42391 & 26.35853 & 0.40000 & 3.14790 & 28.7406 & 30.4618\\
$d=0.4$ & T & 2 & 32 & 9.53879 & 29.06795 & 0.40000 & 3.14243 & 29.5619 & 30.4073\\
$d=0.4$ & T & 2 & 64 & 9.55383 & 31.52737 & 0.40000 & 3.13983 & 29.9661 & 30.3813\\
$d=0.4$ & T & 2 & 128 & 9.52343 & 33.81168 & 0.40000 & 3.13857 & 30.1643 & 30.3687\\
$d=0.4$ & T & 4 & 32 & 9.53880 & 29.06785 & 0.40000 & 3.14236 & 29.5614 & 30.4066\\
$d=0.4$ & Q & 3 & 32 & 9.53429 & 29.06889 & 0.40000 & 3.14489 & 29.5299 & 30.4318\\
\bottomrule\end{tabular}\end{center}
At fixed T basis, changing the grid from level 2 to 4 changes the loss for Eq.~(\Atuning) by at most $0.004$ percentage points. At $K=32$ changing T level 4 to Q level 3 lowers the loss for Eq.~(\Atuning) by $0.125$ percentage points. These shifts include the change in the tuned geometry and measure sensitivity within the tested bases and grids.

\clearpage
\tabhead{S8. Energies (hartree), multiplier in gap units, population transfer and relative kinetic change}{\noindent\footnotesize\textit{Alt text.} At each geometry the constrained energy lies between the unconstrained and reference energies. Negative multipliers restore population to the atomic fragment. The unconstrained transfer is positive and the kinetic change is negative.\par}
\begin{center}\footnotesize\setlength{\tabcolsep}{2.5pt}
\begin{tabular}{lccrrrrrrr}\toprule
Tuning & Basis & Grid & $K$ & $F$ & $E$ & $E_{\rm pop}$ & $s_{\rm ext}$ & Transfer & $\Delta T$ (\%)\\\midrule
Eq.~(\Atuning) & T & 2 & 8 & -763.922371 & -764.302471 & -764.206611 & -0.26465 & 0.11512 & -2.5069\\
Eq.~(\Atuning) & T & 2 & 16 & -3009.080290 & -3009.852253 & -3009.638566 & -0.27344 & 0.12138 & -2.5974\\
Eq.~(\Atuning) & T & 2 & 32 & -11842.598237 & -11844.171765 & -11843.716082 & -0.27836 & 0.12483 & -2.6470\\
Eq.~(\Atuning) & T & 2 & 64 & -46645.166455 & -46648.367457 & -46647.419565 & -0.28102 & 0.12668 & -2.6805\\
Eq.~(\Atuning) & T & 2 & 128 & -183987.900710 & -183994.396288 & -183992.450932 & -0.28249 & 0.12770 & -2.7078\\
Eq.~(\Atuning) & T & 4 & 8 & -763.924284 & -764.304336 & -764.208498 & -0.26461 & 0.11510 & -2.5065\\
Eq.~(\Atuning) & T & 4 & 16 & -3009.091623 & -3009.863513 & -3009.649872 & -0.27341 & 0.12136 & -2.5969\\
Eq.~(\Atuning) & T & 4 & 32 & -11842.600257 & -11844.173826 & -11843.718129 & -0.27837 & 0.12483 & -2.6471\\
Eq.~(\Atuning) & T & 4 & 64 & -46645.074675 & -46648.276360 & -46647.328149 & -0.28107 & 0.12671 & -2.6811\\
Eq.~(\Atuning) & T & 4 & 128 & -183987.811858 & -183994.307645 & -183992.362173 & -0.28250 & 0.12770 & -2.7079\\
Eq.~(\Atuning) & Q & 3 & 32 & -11845.180933 & -11846.750317 & -11846.297801 & -0.27727 & 0.12418 & -2.6234\\
Eq.~(\Atuning) & Q & 3 & 128 & -183942.014940 & -183948.512039 & -183946.568163 & -0.28222 & 0.12755 & -2.6974\\
\midrule
$J_*$ & T & 2 & 32 & -11965.091073 & -11966.246083 & -11966.022980 & -0.16621 & 0.07254 & -1.5565\\
$J_*$ & T & 4 & 32 & -11965.107730 & -11966.262553 & -11966.039509 & -0.16619 & 0.07253 & -1.5563\\
$J_*$ & Q & 3 & 32 & -11967.451041 & -11968.604087 & -11968.382504 & -0.16563 & 0.07217 & -1.5425\\
\midrule
$d=0.4$ & T & 2 & 8 & -761.990293 & -762.391106 & -762.282554 & -0.28906 & 0.12669 & -2.7413\\
$d=0.4$ & T & 2 & 16 & -3005.563773 & -3006.360011 & -3006.131168 & -0.28728 & 0.12799 & -2.7332\\
$d=0.4$ & T & 2 & 32 & -11836.057002 & -11837.658667 & -11837.185184 & -0.28623 & 0.12860 & -2.7254\\
$d=0.4$ & T & 2 & 64 & -46632.460828 & -46635.695361 & -46634.726099 & -0.28564 & 0.12890 & -2.7271\\
$d=0.4$ & T & 2 & 128 & -183961.979202 & -183968.516086 & -183966.544279 & -0.28531 & 0.12905 & -2.7365\\
$d=0.4$ & T & 4 & 32 & -11836.068325 & -11837.670039 & -11837.196550 & -0.28623 & 0.12860 & -2.7254\\
$d=0.4$ & Q & 3 & 32 & -11837.621648 & -11839.223520 & -11838.750488 & -0.28635 & 0.12854 & -2.7136\\
\bottomrule\end{tabular}\end{center}
The added potential is $s_{\rm ext}\kappa_{\rm phys}(\widehat N_A-2p_{\rm grid})$, where $\kappa_{\rm phys}$ is the physical Hartree gap and $p_{\rm grid}$ is the RHF orbital mean on that grid. We bracketed the root of the ground-state population residual at negative $s_{\rm ext}$ and solved for it by Brent's method. Transfer and $\Delta T$ compare unconstrained FCI with RHF. The multiplier $s_{\rm ext}$ is not the $s$ of the two-site model.

\tabhead{S9. Inputs of the two-site model and of the bound in Appendix~B for the geometries of Table~III}{\noindent\footnotesize\textit{Alt text.} The variance and interaction ratios approach 1 as the charge multiplier grows from 8 to 128. The kinetic energy of the pair in scaled units rises from 2.63 to 2.72 and then falls to 2.71. The model transfer rises from 0.119 to 0.128 electrons.\par}
\begin{center}\footnotesize\setlength{\tabcolsep}{4pt}
\begin{tabular}{rrrrrrrr}\toprule
$K$ & $\operatorname{Var}_{\phi^2}(\eta)/R$ & $J_D/\widehat J$ & $a^2t_B(a)$ & $\Delta(c_D)$ & Model $\Delta T$ (\%) & $G$ & $M$\\\midrule
8 & 0.9685 & 0.9774 & 2.6297 & 0.1188 & -2.633 & 0.2409 & 0.8212\\
16 & 0.9825 & 0.9869 & 2.6935 & 0.1233 & -2.633 & 0.2374 & 0.8003\\
32 & 0.9902 & 0.9922 & 2.7165 & 0.1258 & -2.650 & 0.2352 & 0.7938\\
64 & 0.9944 & 0.9951 & 2.7193 & 0.1272 & -2.675 & 0.2337 & 0.7937\\
128 & 0.9968 & 0.9967 & 2.7132 & 0.1280 & -2.701 & 0.2327 & 0.7965\\
\bottomrule\end{tabular}\end{center}
All entries refer to Eq.~(\Atuning) in the T basis at grid level 2. The kinetic energy $t_B(a)$ of the isolated pair is computed in this basis, whereas $a^2t_A=9/2$ is exact. Equation~(\Ainversion) with these values gives the kinetic Model column of Table~III. The quantities $G$ and $M$ are defined in Appendix~B of the article.

At the five geometries tuned by Eq.~(\Atuning) in Table III we also replaced the smooth weight by the indicator of $ay_1<-D/2$, using its own RHF expectation as the target on the same grid. In order of increasing $K$ the loss changed by $+0.00050$, $+0.00393$, $-0.00016$, $+0.00139$ and $-0.00041$ percentage points. This is a quadrature comparison at fixed geometries.

For the 22 calculations in Tables S7 and S8 and for the hydrogen molecule we used Python 3.12.16, PySCF 2.15.0, NumPy 2.5.4 and SciPy 1.18.1. For the 22 calculations we solved the singlet eigenproblem by subspace iteration with dense diagonalization as a fallback. The three rows for $J_*$ repeat the geometries of Table~S6 with this solver and agree with it to the digits shown. Both components of the root residual were below $5\times10^{-11}$ for all 22 calculations. At the multiplier root a Cholesky test in both spin sectors at the computed energy minus $10^{-9}$ in $K^2$ hartree units checked the lowest level numerically. This is separate from the two tests of the RHF determinant in Appendix F, which both succeeded for all 22 calculations. We found a maximum absolute population residual below $2\times10^{-12}$ and a difference between the shifted eigenvalue and the unshifted trial expectation below $10^{-9}(F-E)$. The maxima of the CI eigenvector residual norms before and after applying the multiplier were below $10^{-11}$ in scaled units. These tolerances describe the matrix calculation. They do not control the errors from the orbital basis or the grid.

\clearpage
\section{Enclosures for the limiting numbers}\label{enclosures}
This section gives rational bounds on $a_*$ and $a_*^2t_B$ in Eq.~(\Aslopes), on the limiting kinetic excess in Eq.~(\Ainversion), and on the losses in Table~I. The notation is that of the article, except for symbols introduced below. In particular $R$ denotes $pq$ here, and $C$, $\theta$, $\Delta$, and $\Lambda_j$ have the meanings of Theorem~1 and Table~I. We also use $s$, $X_1$, $r=\sqrt R$, $z=2p-1$, and $d=cR$ as in Appendix~C, and $p_A=p$, $p_B=q$ as in Appendix~D. The pair curve in Fig.~1(b) uses the matrices of Sec.~\ref{twocenter}.
\subsection{Two-center slope}\label{twocenter}
In the next two subsections, $R_{\rm nn}$ is the separation of two unit charges, $\vartheta$ is a spectral parameter, and $\sigma$ is a separation constant.
Let $E_+(R_{\rm nn})$ be the one-electron energy for two unit charges a distance $R_{\rm nn}$ apart, omitting their mutual repulsion. Changing length units gives
\[
 R_{\rm nn}=16/a,\qquad e_B(a)=4E_+(R_{\rm nn})/a,\qquad e_A(a)=-9/(2a).
\]
We compare $E_+(R_{\rm nn})$ with $-2\vartheta^2/R_{\rm nn}^2$ for rational $\vartheta>0$. The positive ground state is axially symmetric and even under interchange of the centers by simplicity. Use prolate spheroidal coordinates $\xi=(r_1+r_2)/R_{\rm nn}$, $v=(r_1-r_2)/R_{\rm nn}$, where $r_i$ are distances to the two centers. The volume element is $(R_{\rm nn}/2)^3(\xi^2-v^2)\,d\xi\,dv\,d\phi$. Multiplying the negative of the shifted operator by $R_{\rm nn}^2(\xi^2-v^2)/2$ gives, in this sector, the sum of two forms in flat measure,
\begin{align}
 \mathcal{M}&=\partial_\xi((\xi^2-1)\partial_\xi)-\vartheta^2\xi^2+2R_{\rm nn}\xi,\qquad 1\le \xi<\infty,\\
 A&=\partial_v((1-v^2)\partial_v)+\vartheta^2v^2,\qquad -1\le v\le 1 .
\end{align}
Thus an upper bound $\mathcal{M}\le-\sigma$ and $A\le \sigma$ gives $e_B(a)\ge-a\vartheta^2/32$. Positive directions for both $\mathcal{M}+\sigma$ and $A-\sigma$ give the reverse strict inequality by taking their product as a trial. This is a comparison of signs of forms, so the change of measure does not change the conclusion.

Set $y=2\vartheta(\xi-1)$, $k=R_{\rm nn}/\vartheta$, and use the normalized Laguerre functions $e^{-y/2}L_n(y)$ in $dy$. For $A$ use normalized even Legendre polynomials of degrees $j=2n$. Both matrices are symmetric tridiagonal. Write $w_i=i^2/(4i^2-1)$. With indexing from zero, the entries are
\begin{align}
 \mathcal{M}_{nn}&=n+(k-n-1)(2n+1)-2\vartheta(2n+1)-\vartheta^2+2R_{\rm nn},\nonumber\\
 \mathcal{M}_{n,n+1}&=(n+1)(n+1-k),\\
 A_{nn}&=-j(j+1)+\vartheta^2(w_j+w_{j+1}),\qquad
 A_{n,n+1}=\vartheta^2\sqrt{w_{j+1}w_{j+2}} .
\end{align}
Indeed after removal of the exponential the radial expression on $L_n$ is
$yL_n'+(k-n-1)yL_n+[-2\vartheta(2n+1)-\vartheta^2+2R_{\rm nn}]L_n$ by the Laguerre equation. Use $yL_n'=n(L_n-L_{n-1})$ and the three-term recurrence. Multiplication by $v$ on normalized Legendre polynomials has successive coefficients $\sqrt{w_i}$.

\head{Domain of comparison.}
By symmetry it suffices to consider smooth compactly supported tests in this sector away from the axis. Such tests are dense in the physical $H^1$ sector. Approximate in $H^1(\mathbb R^3)$ by smooth compactly supported functions and average over the symmetries. Fix one such approximant $w$, supported in a bounded cylinder $\mathcal C$. Let $\chi_\epsilon$ rise linearly in the logarithm of the cylindrical radius from zero at $\epsilon^2$ to one at $\epsilon$, constant elsewhere. Then $\norm{w\nabla\chi_\epsilon}_2^2\le\norm{w}_\infty^2\int_{\mathcal C}|\nabla\chi_\epsilon|^2=O_w(1/|\log\epsilon|)$. Dominated convergence handles the other terms in $\chi_\epsilon w-w$ and its gradient. Mollify away from the axis and average again. In $(\xi,v)$ the resulting tests have compact support in the open rectangle. Their expansion coefficients decay faster than any inverse power of the two indices by repeated integration by parts with $-\partial_y(y\partial_y)+y/4$ and $-\partial_v((1-v^2)\partial_v)$, whose eigenvalues are $n+1/2$ and $j(j+1)$. Boundary terms vanish. Expanding both the test and its image under $\mathcal{M}+A$ in the complete product basis gives the matrix form by Parseval. Quadratic growth of the entries permits truncation, and density gives the comparison. Conversely the finite product trials are in physical $H^1$ since the distances are Lipschitz and the radial factor decays exponentially.

\subsection{Finite tests with tail bounds}
We use exact rational arithmetic (Python \texttt{fractions.Fraction}) for the six sign tests below. The programs described in the Data Availability statement of the article reproduce the pivots and tail comparisons. Finite trials suffice for the U rows below. The L rows also require control of the omitted modes. Let $\mathcal{M}_N,A_N$ be the principal sections on indices $0,\ldots,N-1$ with $N=24$. To bound the infinite forms from above, add $N(N-k)$ and $\vartheta^2$ to their respective last diagonal entries, giving $\widehat{\mathcal{M}}_N,\widehat A_N$. Here $1<k<2$ for every row. Bounding each off-diagonal term from index $N-1$ onward by its absolute coefficient times the sum of the two squared amplitudes leaves upper bounds on the two tails
\[
 -2\vartheta(2N+1)-\vartheta^2+2R_{\rm nn} < -\sigma,\qquad
 -2N(2N+1)+3\vartheta^2 < \sigma .
\]
The radial estimate follows by summing the diagonal and both neighboring entries in each tail row. The angular estimate uses the bound $\vartheta^2$ on each entry of the multiplication matrix.

The columns below specify integers. L gives a lower bound and U an upper bound on $e_B(a)$, in each case $-a\vartheta^2/32$.
\begin{center}
\begin{tabular}{crrr}
\hline
 & $10^9 a$ & $10^{17}\vartheta$ & $10^{17}\sigma$\\\hline
 U&8364134375&143469717987794427&75265204387979203\\
 L&8364134375&143469717987794447&75265204387979253\\
 U&8364134376&143469717974485687&75265204372719202\\
 L&8364134376&143469717974485707&75265204372719252\\
 L&8364133375&143469731296536291&75265219647982229\\
 L&8364135376&143469704665746554&75265189112721279\\\hline
\end{tabular}
\end{center}
The paired $\vartheta$ values differ by $2\times10^{-16}$. Use exact rationals throughout the sign tests to avoid loss of significance. For diagonal $b_i$ and squared off-diagonal entries $f_i$, start with $\pi_0=b_0$ and take $\pi_{i+1}=b_{i+1}-f_i/\pi_i$ while $\pi_i>0$. On every L row all pivots are positive for $-\sigma I-\widehat{\mathcal{M}}_N$ and $\sigma I-\widehat A_N$. On each U row the test encounters a nonpositive pivot for each of $(10^{-20}-\sigma)I-\mathcal{M}_N$ and $(10^{-20}+\sigma)I-A_N$. Hence both trial directions have a strictly positive margin.

\subsection{Secants at the crossing}

Write $\alpha=8.364134375$, $\beta=8.364134376$, $h=10^{-6}$, and denote the table bounds by $L(a)$ and $U(a)$. We have $L(\alpha)>e_A(\alpha)$ and $U(\beta)<e_A(\beta)$, so $\alpha<a_*<\beta$. The ground energy $e_B(a)$ is concave as an infimum of affine functions. Its derivative at the crossing is $t_B$ by simplicity and the variational principle. Therefore
\[
 2.4829705 < \alpha^2\frac{L(\beta+h)-U(\beta)}h
 \le a_*^2t_B \le \beta^2\frac{U(\alpha)-L(\alpha-h)}h <2.4829710.
\]
\subsection{The smaller stability margin}
For $p=4/5$, $c=78/25$, the decreasing expression in Eq.~(\Aroot) changes sign between $s_-=0.098875241864$ and $s_+=0.098875241865$. The positive numerator and denominator in Eq.~(\Aloss) both decrease on that interval, so opposite endpoints give $0.1670610378<\Delta<0.1670610379$. With $a_*^2t_A=9/2$, substitution in Eq.~(\Aresult) yields
\begin{equation}\label{fraction}
 0.04112769 < \lim_{K\to\infty}\frac{T_{\HF}-T_{\ex}}{T_{\HF}}
 =\frac{\Delta(t_A-t_B)}{2pt_A+2(1-p)t_B}<0.04112771.
\end{equation}
The strict limiting margin gives an excess above $4.11\%$ for all sufficiently large $K$ without a numerical threshold on $K$.

\subsection{The larger stability margin and the two losses}
For $p=17/20,c=160/51$, the root in Eq.~(\Aroot) lies between $0.05813977$ and $0.05813978$. Use $X_1/r=cz/(1+d+s)$ to work with rationals. Bounding the numerator and denominator of Eq.~(\Aloss) at opposite ends, then using the slope enclosure above, puts Eq.~(\Ainversion) between $0.0310516$ and $0.0310518$.

For the loss fractions we use tighter brackets. The entries in the second column below give the lower endpoint of a bracket of width $10^{-14}$ for $s$ after division by $10^{14}$. The residual in Eq.~(\Aroot) changes sign across each bracket. The last two columns specify trial points in Eqs.~(\Achord) and (\Aarc).
\begin{center}
\begin{tabular}{crrr}
\toprule
$p$ & $\lfloor10^{14}s\rfloor$ & $10^{15}u_{\popc}$ & $10^{15}u_m$\\
\midrule
$17/20$ & 5813977534029 &146301264106227 &146242342712233\\
$4/5$ &9887524186447 &193118238694499 &192953647742627\\
\bottomrule
\end{tabular}
\end{center}

For each summand of $C$ bracket the square root of $u(p_i-u)/R$ between consecutive multiples of $10^{-18}$ by squaring. Set $x=1-C$. At all trial points $0<x<1/16$. To evaluate the angular term and its derivative, use
\begin{equation}
 L(x)=\frac{\arccos(1-x)}{\sqrt{2x-x^2}}=\sum_{j\ge0}a_j x^j,
 \qquad a_0=1,\quad a_j/a_{j-1}=j/(2j+1).
\end{equation}
The recurrence follows from $(2x-x^2)L'+(1-x)L=1$. The remainder after degree ten is at most $2(x/2)^{11}$. Integrating from zero to $x$ gives $\theta^2/2$ and bounds its error by $2x(x/2)^{11}$. Substitution gives $|f'(u_j)|<10^{-11}$ for each corresponding objective $f$. Convexity brackets its minimum between $f(u_j)-q|f'(u_j)|$ and $f(u_j)$. Inserting the endpoints in Eq.~(\Alosses) gives a population loss between $30.355576\%$ and $30.355577\%$ and a density loss between $30.547749\%$ and $30.547750\%$ for $p=17/20$. For $p=4/5$ the intervals are $29.801325\%$ to $29.801326\%$ and $30.104053\%$ to $30.104054\%$. The bracket for $s$ in the first row, with the numerator and denominator of Eq.~(\Aloss) bounded at opposite ends, gives $0.1292372393<\Delta<0.1292372394$. These are the values in Table~I.